%% file: main.tex
\pdfoutput=1
\RequirePackage[svgnames,table]{xcolor}%
\documentclass[11pt,letterpaper]{mystyle}
\usepackage[comma,numbers,compress]{natbib}
\usepackage{fancyvrb}
\fvset{fontfamily=zi4}%
\usepackage{algorithm}
\usepackage[noend]{algorithmic}
\usepackage{array}
\usepackage{xurl}
\usepackage{fontawesome5}
\usepackage[all]{hypcap}
\usepackage{cleveref}
\newcolumntype{P}[1]{>{\raggedright\arraybackslash}p{#1}}
\tcbuselibrary{skins,breakable}

\definecolor{SCAccentSoft}{HTML}{FBE6D8}%
\definecolor{SCInk}{HTML}{1D1C1A}%
\definecolor{SCMuted}{HTML}{8A857B}%
\definecolor{SCAccentInk}{HTML}{B8460B}%
\definecolor{SCTeal}{HTML}{17756C}%

\hypersetup{citecolor=SCTeal, linkcolor=SCTeal, urlcolor=SCAccentInk,
  pdftitle={Verified Experience and Shared Skills for Safe, Speedy, Self-Evolving Coding Agents},
  pdfauthor={Guangyuan Wang, Wei Deng, Langlin Wan, Yinling Zhang, Shilong Liu}}
\renewcommand{\titlefont}{\centering\color{SCInk}\normalfont\fontsize{21}{25}\selectfont}
\renewcommand{\headingfont}{\color{SCAccentInk}\bfseries\fontsize{13}{14}\selectfont}
\renewcommand{\headrule}{\color{SCMuted}\DefaultHeadRule}
\renewcommand{\footrule}{\textcolor{SCMuted}{\DefaultFootRule}}
\tcbset{titlebox/.style={enhanced, colback=SCAccentSoft!60!white, colframe=SCAccentSoft!85!SCAccentInk, boxrule=0.5mm, arc=2mm,
  auto outer arc, left=5mm, right=5mm, top=5mm, bottom=5mm}}
\newcommand{\projectpageurl}{https://al2wang.github.io/s-code/}
\newcommand{\codeurl}{https://github.com/sai-foundation/s-code}
\newcommand{\projectlinks}{{\normalfont\small
  \textcolor{SCAccentInk}{\faGlobe}\,\href{\projectpageurl}{\textbf{Website}}\quad
  \textcolor{SCAccentInk}{\faGithub}\,\href{\codeurl}{\textbf{Code}}}}
\newcommand{\titlelogo}{\href{\projectpageurl}{\raisebox{-0.3em}{\includegraphics[height=1.3em,
  trim=131bp 227bp 131bp 35bp]{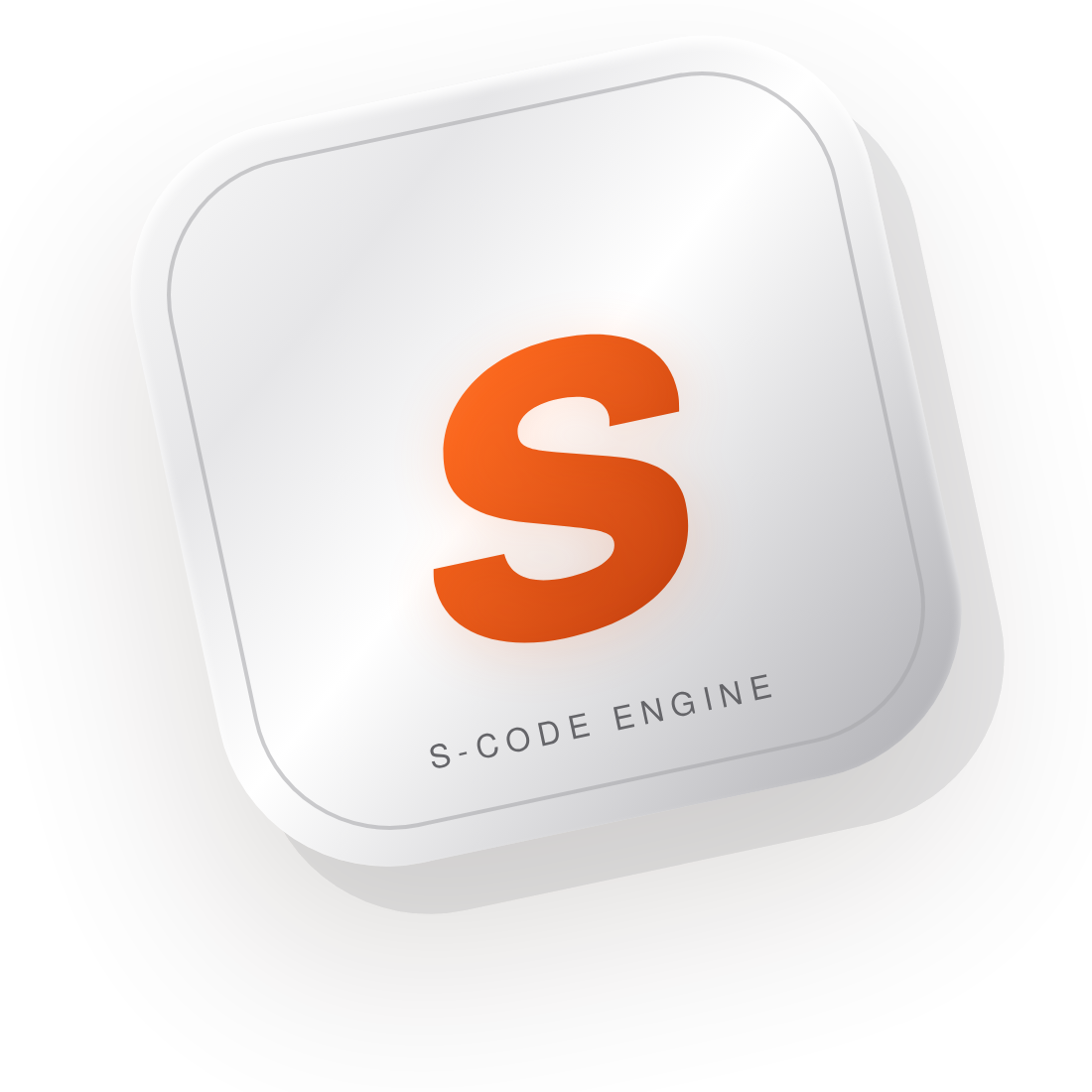}}}\hspace{0.35em}}
\makeatletter
\renewcommand{\maketitle}{%
  \vphantom{a}\vspace{-10mm}%
  \begin{tcolorbox}[titlebox]
  \bgroup\setlength{\parindent}{0pt}
    \vskip6pt
    {\centering\titlefont\@title\par}
    \vskip11pt
    {\centering\@author\par}
    \vskip13pt
  \egroup
  {\abscontent}%
  \thispagestyle{firststyle}
  \end{tcolorbox}}
\makeatother

\newcommand{\scode}{S-Code}
\newcommand{\Exp}{Experience}
\newcommand{\Exps}{Experiences}
\newcommand{\luna}{GPT-5.6-luna}
\newcommand{\cz}{\textsc{Base}}%
\newcommand{\co}{\textsc{Memory}}%
\newcommand{\ct}{\textsc{Gated}}%
\newcommand{\cth}{\textsc{Random}}%
\newcommand{\cskill}{\textsc{Skill}}%
\newcommand{\csm}{\textsc{Simple Memory}}%
\newcommand{\calw}{\textsc{Always}}%

\colorlet{algcomment}{SCTeal}

\algsetup{indent=1.2em,linenosize=\scriptsize}
\makeatletter
\newcommand{\PROCEDURE}[2]{\STATE\textbf{procedure} \textsc{#1}$(#2)$\begin{ALC@g}}
\newcommand{\ENDPROCEDURE}{\end{ALC@g}}
\newcommand{\WITH}[1]{\STATE\textbf{with} #1 \textbf{do}\begin{ALC@g}}
\newcommand{\ENDWITH}{\end{ALC@g}}
\newcommand{\TRANSACTION}{\STATE\textbf{transaction}\begin{ALC@g}}
\newcommand{\ENDTRANSACTION}{\end{ALC@g}}
\makeatother
\newcommand{\Proc}[1]{\textsc{#1}}
\crefname{algorithm}{Algorithm}{Algorithms}
\crefname{appendix}{Appendix}{Appendices}
\Crefname{appendix}{Appendix}{Appendices}
\Crefname{algorithm}{Algorithm}{Algorithms}

\usepackage{float}
\usepackage{placeins}
\begin{document}

\title{\titlelogo\textcolor{SCAccentInk}{Verified Experience} and \textcolor{SCTeal}{Shared Skills}\\for Safe, Speedy, Self-Evolving Coding Agents}
\runningtitle{Verified Experience and Shared Skills for Safe, Speedy, Self-Evolving Coding Agents}

\author{%
  Guangyuan Wang$^{1,2,*}$, Wei Deng$^{3}$, Langlin Wan$^{4}$, Yinling Zhang$^{5}$, and Shilong Liu$^{6,7,*}$
  \protect\\[2mm]
  {\normalfont\small
  \mbox{$^{1}$Mila -- Quebec Artificial Intelligence Institute}\quad
  \mbox{$^{2}$McGill University}\quad
  \mbox{$^{3}$Independent Researcher}\quad
  \mbox{$^{4}$Carnegie Mellon University}\quad
  \mbox{$^{5}$The Ohio State University}\quad
  \mbox{$^{6}$Columbia University}\quad
  \mbox{$^{7}$Princeton University}}
  \protect\\[2mm]
  \projectlinks}
\date{}

\begin{abstract}
Coding agents often meet similar failures across sessions, yet a new session usually starts without what earlier sessions learned. We present the self-evolution layer of \scode{}, an open-source coding harness that turns an agent's verified repairs into short reusable lessons, called \Exps{}, while model weights and agent code stay fixed. The harness distills a candidate \Exp{} when a failing check passes after an edit and admits it to later sessions only after approval; a published Skill reaches other agents once two evaluators other than its publisher report qualifying results. On recurring coding and terminal tasks, \Exps{} raised success over no memory by 10.6 and 12.0 percentage points at two call budgets, both significant after Holm correction, and used 22 to 23\% fewer model calls per solved task. Their success also exceeded that of a summary memory built from the same source runs in every suite and at both budgets. Gains were largest on targets that share the source procedure and smaller on adapted subsets of nine public benchmarks. A coding agent's verified repairs can thus become lessons that it and its team reuse under explicit control.
\end{abstract}

\maketitle
\correspondingauthor{$^{*}$Corresponding authors: Guangyuan Wang (\href{mailto:guangyuan.wang@mila.quebec}{guangyuan.wang@mila.quebec}) and Shilong Liu (\href{mailto:sl6222@columbia.edu}{sl6222@columbia.edu}).}

\section{Introduction}\label{sec:intro}

\begin{figure}[!htbp]
\centering
\includegraphics[width=\linewidth]{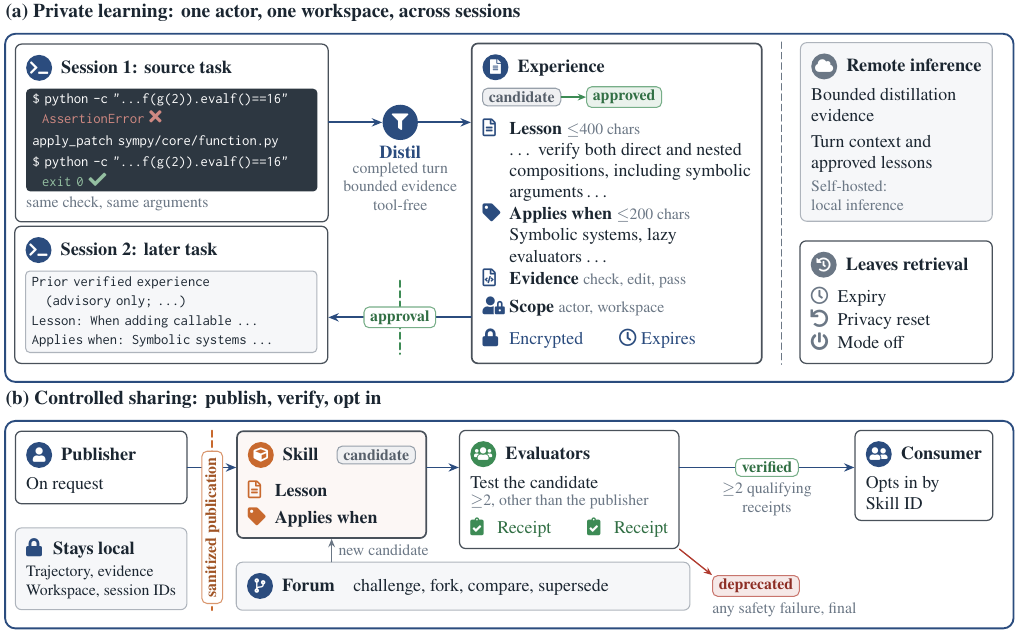}
\caption{Private learning and controlled sharing in \scode{}. (a) A source session in which a check fails, the agent edits the code and the same check passes yields a candidate \Exp{} (full record in \Cref{fig:artifact}). Approval, by the owner or through an eligible evaluation, admits it to retrieval for later sessions of the same actor and workspace. (b) Publication sends a sanitized Skill to the registry; two evaluators other than the publisher test the candidate, their receipts verify it, and consumers opt in. Forum forks become new candidates.}
\label{fig:lifecycle}
\end{figure}

When a coding agent fixes a bug, it often leaves a small record of how it found the fix: it writes a check, watches it fail, edits the code and reruns the check until it passes. In one of our SWE-bench runs, the agent was fixing how SymPy evaluates implemented functions: its check of a nested call failed, it edited the evaluation code, and the check then passed (\Cref{fig:lifecycle,fig:artifact}). The repair carried a habit worth keeping: when adding evaluation behavior, verify nested compositions as well as direct calls. Coding agents come back to the same repositories and meet the same kinds of failure over many sessions. A new session usually starts without the previous session's context, so whatever the agent learned during a repair is lost unless the harness keeps it. A harness that stores such lessons and returns them at the right moment lets an agent improve with use while its model stays fixed.

The useful part of a repair comes mixed with everything else in the trajectory. The SymPy trajectory also held a file path, error output and code that a later session has no use for, and some lessons we recorded came from incidental noise in a check's output. A transcript can also contain credentials, private project details and text that reads like an instruction, which a later prompt could leak or obey. A harness that learns from repairs must therefore decide which evidence becomes a lesson, who approves it, where it may be reused and when it may reach other people.

Prior systems already keep lessons from past trajectories and return them by similarity, and several test a skill before admitting it (\Cref{sec:related}). ExpeL~\citep{zhao2024expel}, ReasoningBank~\citep{ouyang2026reasoningbank} and SWE-Exp~\citep{chen2025sweexp} label their source trajectories with an environment's success signal, a model judge or ground truth. Voyager~\citep{wang2024voyager} admits a skill after a critic confirms success, and SkillGen~\citep{ma2026skillgen}, the closest work, after paired runs on its construction tasks show a net gain. In each, the pipeline that builds a lesson also admits it, and the papers do not report who may read a stored lesson or what evidence another user needs before adopting it. Both questions matter once a harness serves several people: 26.1\% of over 31{,}000 marketplace skills contained at least one vulnerability~\citep{liu2026skillsinthewild}, and query-only attacks can plant malicious records in agent memory~\citep{dong2025minja}.

We present the self-evolution layer of \scode{}~\citep{scode2026repo,scode2026docs}, an open-source coding-agent harness. Here self-evolution means that a store of short lessons and their status change while model weights, agent code and the retrieval policy stay fixed. The layer has a private and a shared lifecycle (\Cref{fig:lifecycle}). In the private lifecycle, a completed turn in which a check failed, the agent edited the code and the same check then passed yields a candidate \Exp{}: a lesson with an applicability statement, distilled from bounded evidence of the repair by one tool-free model call. Approved \Exps{} return to later sessions of the same actor and workspace as untrusted advisory context. In the shared lifecycle, an owner can publish an approved \Exp{} as a sanitized Skill for other agents.

Three decisions distinguish \scode{} from the systems above (\Cref{tab:related}). \emph{Evidence.} The acquisition signal is the agent's own check, which failed and then passed after an edit, so any repository with a runnable check can supply lessons without a model judge, ground-truth label or gold patch. \emph{Ownership.} An \Exp{} belongs to the actor and workspace that produced it and is stored encrypted. Ordinary retrieval excludes a candidate until its owner, or an eligible evaluation under the configured promotion policy, approves it; before approval, its content reaches a model only in the distillation call that writes it and in evaluation runs that test it. Every decision leaves an audit record, and approved lessons arrive as untrusted context, so a stored instruction cannot change the agent's permissions. \emph{Sharing.} The registry verifies a Skill only on qualifying receipts from two evaluators other than its publisher, each a separate authenticated principal. Retrieval follows simple rules, the newest approved \Exps{} in scope in the product and a thresholded lexical router in our experiments, so the experiments test the lessons that these decisions admit.

Our contributions are:
\begin{enumerate}
\item \textbf{Evidence-grounded acquisition and controlled private reuse.} Precise rules for when a turn yields a candidate \Exp{}, how each of three promotion policies may admit it, and which approved \Exps{} a later session retrieves (\Cref{sec:method:acquire,sec:method:admit}).
\item \textbf{Independently evaluated sharing and collaborative refinement.} A publication path in which the registry recomputes each evaluator's receipt from raw counts and verifies a Skill only when two evaluators other than the publisher submit qualifying receipts, together with challenges, forks and comparison-gated supersession for refining shared Skills (\Cref{sec:method:share,sec:method:refine}).
\item \textbf{A controlled evaluation that separates the lesson from the memory that holds it.} The studies of recurring suites, public benchmarks and transfer distance compare \Exps{} with a summary memory built from the same source trajectories and use three disjoint source histories, and content ablations remove a lesson's procedure or its applicability condition. We measure acquisition, delivery, success, transfer distance, accumulation, sharing and cost separately and report every comparison with its uncertainty (\Cref{sec:experiments}).
\end{enumerate}

Reuse helped most where tasks recur. On two suites of recurring coding and terminal tasks, each with 36 targets and three disjoint source histories, \Exps{} raised success over no memory by 10.6 and 12.0 percentage points at budgets of 24 and 48 model calls, and both gains remain significant after Holm correction over the four primary comparisons (\Cref{sec:reuse}). Their gains over a summary memory of the same source runs, 4.6 and 6.9 points, were positive in every suite and budget. The content ablations show what a lesson changes: with its stored procedure, the agent completed the relevant check more than twice as often as with the summary, and its applicability condition kept the procedure off most near-miss tasks (\Cref{sec:mechanism}). A source prompt that asks the agent to rerun its check raised approved lessons from 37 to 66 of 144 sources (\Cref{sec:acquisition}). Gains were largest on near-transfer targets, 8.3 points over the summary memory, and \Exps{} had more successes than no memory on all nine adapted benchmark subsets (\Cref{sec:transfer}). Verification admitted two of three shared Skills (\Cref{sec:sharing}), and \Exps{} used 22 to 23\% fewer model calls per solved task than no memory (\Cref{sec:cost}). \Cref{tab:claims} maps each claim to its test, and \Cref{tab:allcomparisons} lists every comparison. Lessons from an agent's own verified repairs thus improve its later work on recurring tasks, while approval and verification control who may reuse each lesson.

\section{Background and Problem Formulation}\label{sec:problem}

\subsection{Coding agents and persistent experience}\label{sec:problem:setting}
A coding agent works on a task inside a workspace, usually a repository checkout. During a turn it issues tool calls: it reads and edits files and runs commands such as tests or scripts, and it observes their output and exit status. A turn ends when the agent stops or reaches a budget, and a session can hold several turns. The model's context usually ends with the session. What persists is whatever the harness stores outside the model, and anything it stores will shape later sessions, possibly for other users. The harness therefore has to decide what is kept, in which scope, and with what authority it returns to a prompt.

\subsection{What makes learning from coding trajectories difficult}\label{sec:problem:difficulties}
Five properties of coding work shape the design. For each, we state the difficulty and the choice \scode{} makes.

\paragraph{Local evidence and later utility are different outcomes.} A check that fails, and passes after an edit, shows that the agent repaired something it could observe. Whether the task's hidden tests pass, and whether a lesson drawn from the repair helps a later task, are separate outcomes. \scode{} uses the observed repair as its acquisition signal, because any repository with a runnable check provides one, and it measures task success and later utility separately (\Cref{sec:problem:objectives}).

\paragraph{Trajectories carry private and untrusted material.} A transcript can contain project paths, credentials, incidental warnings and text that reads like an instruction. Stored verbatim, such content could leak private details or gain authority over later sessions. \scode{} distills a lesson from bounded evidence in one tool-free call, drops evidence that matches its secret-detection rules, and returns approved lessons to later prompts as untrusted advisory context that leaves permissions unchanged.

\paragraph{A lesson needs a scope.} A general habit, such as rerunning the failing check after an edit, may help many tasks. A lesson about one module's quirks may distract an agent working elsewhere, and every injected lesson costs input tokens. Each \Exp{} therefore carries an applicability statement, belongs to the actor and workspace that produced it, and expires after 90 days.

\paragraph{Sharing widens the audience.} Once shared, a lesson that its owner approved for personal reuse may reach users who have not inspected its source trajectory. Private admission and shared verification therefore need different decisions. The owner can approve a private \Exp{}; a Skill becomes available to others after evaluators other than its publisher report qualifying results.

\paragraph{Learning opportunities depend on the task.} The acquisition signal exists only when the agent fails a check it can rerun and then repairs the code. An agent that writes a correct patch on its first try, or whose check passes for any output that executes, can solve a task without producing one. Acquisition rates therefore vary across benchmarks, and the evaluation measures them before it measures utility.

\subsection{Task and state}\label{sec:problem:state}
An actor works on tasks in a workspace. Each turn of work leaves a trajectory of tool calls and observations, a repair in that trajectory can yield an \Exp{} in the actor's private store for that workspace, and an approved \Exp{} can be published as a Skill in a shared registry. \Cref{tab:state} defines each entity and symbol, and \Cref{tab:terms} in \Cref{app:impl} lists the same terms as the code defines them.

\begin{table}[!htbp]
\centering\footnotesize
\caption{Entities and notation. The last column gives the rule that \scode{} applies to each entity.}
\label{tab:state}
\begin{tabular}{@{}P{0.14\linewidth}P{0.1\linewidth}P{0.4\linewidth}P{0.27\linewidth}@{}}
\toprule
Entity & Symbol & Definition & Rule \\
\midrule
\multicolumn{4}{@{}l}{\textit{Principals and scope}} \\
Actor & $a$ & An authenticated principal within an organization and team. & Owns its \Exps{}; file protections are configured per actor. \\
Workspace & $w$ & A project, identified by the SHA-256 hash of its workspace URI. & Scopes the private store. \\
Privacy reset & $\rho_a$ & A change to actor $a$'s file protections; $\rho_a$ is the time of the last reset ($-\infty$ if there is none). & Retires everything the actor acquired before it. \\
\addlinespace
\multicolumn{4}{@{}l}{\textit{Work and observations}} \\
Task & $x$ & A request the agent works on in $w$. & \\
Turn & $t$ (index) & One episode of work on a task, ending as completed, failed or paused for the user. & The private store is updated after each turn (\Cref{eq:update}). \\
Trajectory & $\tau$ & The turn's sequence of tool calls and observations. & Source of candidate \Exps{} (\Cref{alg:acquire}). \\
Verifier observation & $\iota$ & A command run through \texttt{run\_command} and whether it exited with status zero; $\iota$ is the SHA-256 hash of its complete canonical arguments. & Equal $\iota$ identifies a rerun of the same check. \\
Edit observation & & A file that the runtime reports as written by \texttt{apply\_patch}. & \\
\addlinespace
\multicolumn{4}{@{}l}{\textit{Stored knowledge}} \\
\Exp{} & $e=(\ell,\alpha,\epsilon,s)$ & A lesson $\ell$ of at most 400 characters (2{,}000 for a fallback lesson), an applicability statement $\alpha$ of at most 200, bounded evidence $\epsilon$ and a status $s\in\{\textit{candidate},\textit{approved},\textit{rejected}\}$. & A candidate is stored and never retrieved by ordinary sessions; an approved \Exp{} is retrievable by its owner; approval and rejection are final. \\
Private store & $M_{a,w}$ & The \Exps{} of actor $a$ in workspace $w$. & Changes only through \Cref{eq:update}. \\
Decisions & $d_t$ & The decisions and evaluations recorded by authorized principals since turn $t$. & May approve or reject candidates (\Cref{alg:admit}). \\
Skill & & A sanitized lesson and applicability statement with a content digest. & Status \textit{candidate}, \textit{verified} or \textit{deprecated}. \\
Shared registry & $S$ & The store that holds published Skills. & Verification rules in \Cref{sec:method:share}. \\
\bottomrule
\end{tabular}
\end{table}

After turn $t$ the private store changes only through acquisition and authorized decisions,
\begin{equation}\label{eq:update}
M^{t+1}_{a,w} \;=\; U\bigl(M^{t}_{a,w},\,\tau_t,\,d_t\bigr),
\end{equation}
where $U$ may add a candidate distilled from $\tau_t$ (\Cref{alg:acquire}) and applies the decisions $d_t$ (\Cref{alg:admit}). $U$ may keep a candidate indefinitely without admitting it. Product retrieval reads approved, unexpired records of $M_{a,w}$ created after $\rho_a$, newest first (\Cref{eq:retrieve}), and the experiments replace it with a fixed lexical router (\Cref{sec:eval}). Model weights, agent code and the retrieval policy stay fixed within every evaluated configuration.

\subsection{Objectives and boundaries}\label{sec:problem:objectives}
The layer has four operational objectives: acquire compact lessons from observed repairs; control which lessons are admitted and who may read them; reuse admitted lessons as advisory context; and let teams share lessons that evaluators other than the publisher have tested. The evaluation measures five properties of a lesson separately. \emph{Acquisition}: the harness records a candidate. \emph{Approval}: an authorized decision admits it to its owner's retrieval. \emph{Exposure}: a later request contains it. \emph{Skill verification}: two evaluators other than the publisher reported counts that satisfy the eligibility rule, with a clean poisoning probe. \emph{Utility}: requests that receive the lesson succeed more often than matched requests without it and than matched requests that receive a summary of the same source trajectories, measured by the paired difference of \Cref{eq:delta}. A recovery shows that a check passed after an edit, and an eligible evaluation shows that reported counts satisfied a count-based rule. Task correctness is graded separately with hidden tests, and the general safety of a lesson lies outside what either signal measures.

\section{Method: Controlled Self-Evolution in \scode{}}\label{sec:method}
The self-evolution layer adds four mechanisms to the harness: acquisition of candidate \Exps{} from corrective trajectories, admission and scoped private reuse, publication and independent verification of shared Skills, and collaborative refinement of those Skills. \Cref{alg:acquire,alg:admit,alg:skills} state the first three as short procedures, each preceded by what it is for. \Cref{app:impl:exact} gives their exact guards and state transitions as implemented, and \Cref{tab:algabstract} maps each step of the short forms to those rules.

\subsection{From corrective trajectories to candidate Experiences}\label{sec:method:acquire}
\Cref{alg:acquire} keeps a small, reviewable lesson from a repair the agent has just made. The stored lesson waits as a candidate until \Cref{alg:admit} admits it to reuse. In the SymPy session of \Cref{fig:lifecycle}, the agent's check of a nested call failed, the agent edited \texttt{sympy/core/function.py}, and the same check then passed. \Cref{alg:acquire} turns that sequence into the candidate of \Cref{fig:artifact}a, whose lesson is to test nested compositions as well as direct calls when adding evaluation behavior. Its one helper, \Proc{Distill}, makes a single tool-free model call on the bounded evidence and returns a short lesson with an applicability statement. When that call fails or its reply is invalid, the procedure uses a fallback lesson built deterministically from the evidence.

The acquisition signal is built from observations the harness already makes while the agent works. The agent core records a bounded corrective trace while the turn runs, so the trace survives context compaction and is carried across approval, question and tool-limit resumes. Each \texttt{run\_command} process that exits produces a verifier observation with its identity, display arguments, outcome and a failure excerpt of at most 300 characters; the run passes when it exits with status zero. A command that never started, for example because of a spawn or sandbox error, a command killed at its timeout, and a call that was denied or still awaits approval produce no observation, and an error while delivering a finished result leaves the observed outcome unchanged. Each file reported as written by \texttt{apply\_patch} is an edit observation. Because a verifier is identified by the hash of its complete arguments, two runs match only when their full arguments are identical, and a repair counts only when the same check passes again.

\Cref{alg:acquire} runs as a background task after a turn completes, so the turn returns without waiting for it, and its errors are logged while the turn keeps its outcome. Modes \texttt{observe} and \texttt{verified} both acquire; mode \texttt{off}, the default, acquires nothing. The repair it selects meets four conditions. The turn completed and started after the actor's last privacy reset. The last check run in the turn passed. For the chosen check, an edit lies between its most recent failure and its final, passing run, and no edit follows that pass. Among the checks that qualify, the one whose final run came last is chosen (\Cref{eq:segment} in \Cref{app:impl:exact}). The evidence names that check, its latest failure excerpt, up to ten edited paths and the number of failures since its previous success. Evidence that matches the harness's secret-detection rules produces no candidate, and the procedure does not try another check. The selected sequence records an observed recovery and leaves open whether the edit caused the pass; task success and later usefulness are measured separately (\Cref{sec:experiments}). Turns that end at a limit cannot contribute: the product runtime allows 48 model calls and 64 tool calls per turn, and a turn at the model-call limit ends as failed while one at the tool-call limit pauses for the user.

\begin{algorithm}[!htbp]
\caption{Turn a completed repair into a candidate lesson}\label{alg:acquire}
\small\raggedright
\begin{algorithmic}[1]
\REQUIRE \textit{trace} of a finished turn by actor $a$ in workspace $w$
\ENSURE a candidate lesson in the private store $M_{a,w}$, or nothing
\PROCEDURE{Acquire}{\textit{trace},a,w}
\STATE \textbf{if} collection is off, the turn did not complete, or the actor reset its privacy settings after the turn began \textbf{then return}
\STATE \textit{repair} $\gets$ the check whose final run passed most recently, after an edit that followed its latest failure, with no edit after that pass \COMMENT{\Cref{eq:segment}}
\STATE \textbf{if} no check qualifies, or the last check run in the turn failed, \textbf{then return}
\STATE \textit{evidence} $\gets$ the check, its failure excerpt, the edited paths and its failure count, each bounded
\STATE \textbf{if} \textit{evidence} matches a secret pattern \textbf{then return}
\STATE \textit{lesson} $\gets$ \Proc{Distill}$(\textit{evidence})$, or a fallback built from \textit{evidence}; screen it for secrets
\STATE under the actor's privacy lock: \textbf{if} no reset has occurred since \textit{evidence} was stamped, store \textit{lesson} in $M_{a,w}$ as an encrypted \textit{candidate}
\STATE after the store commits, record a creation event
\ENDPROCEDURE
\end{algorithmic}
\end{algorithm}

\Proc{Distill} turns the evidence into a lesson about the class of mistake and the habit that catches it. It makes one tool-free call to the session's model at temperature 0, limited to 512 output tokens and a 15-second deadline, through the harness's observed-provider wrapper, which re-checks file protections at dispatch. The request contains the bounded evidence alone. The prompt asks for a lesson without file names, line numbers, exact commands, specific values or the task's answer, and it forbids suggestions that weaken tests, permissions, sandboxing or security policy. A valid reply is a JSON object with exactly two non-empty strings within their length limits that passes screens for secrets, ten weakening markers, echoed edited paths and references of the form ``line $n$''. A timeout, an error, an invalid reply or evidence too large to send yields a deterministic fallback lesson built from the evidence. The chosen lesson is screened for secrets once more.

The candidate is then stored. The procedure takes the read side of the actor's protection lock, rechecks that the privacy cutoff is the one stamped on the evidence, and inserts the encrypted candidate while still holding the lock. A privacy reset takes the write side, so it either completes first, and the candidate is discarded even if a lesson is ready, or waits until the candidate is stored and then retires it. Lessons, evidence and evaluation results are sealed with the harness's AES-256-GCM codec, and the creation audit event follows the committed insert. Ordinary retrieval never returns a candidate. \Cref{fig:artifact} shows an approved \Exp{} acquired in our experiments and the context item a later turn receives.

\begin{figure}[!htbp]
\centering\scriptsize
\begin{minipage}[t]{0.52\linewidth}
\textbf{(a) Approved \Exp{} from a real source run} (sympy/core, an earlier SWE-bench Verified source run)
\begin{Verbatim}[frame=single,fontsize=\scriptsize]
id        exp_01M434DE0ETTRPABBG7C4HEDM2
status    candidate -> approved
verifier  python -c "...implemented_function('f',
          lambda y: y**2) ... assert f(g(2)).evalf()
          == 16 ..."
excerpt   ... AssertionError
edited    sympy/core/function.py   failed_attempts 1
distill    status distilled, 407 in / 178 out tokens
lesson    When adding callable evaluation behavior,
          verify both direct and nested compositions,
          including symbolic arguments, and confirm
          temporary implementation state can be
          removed cleanly. These cases catch incorrect
          propagation and leaked state that simple
          examples miss.
applies   Applies to symbolic systems, lazy evaluators,
          and any API where user-defined operations
          compose and may temporarily alter runtime
          behavior.
\end{Verbatim}
\end{minipage}\hfill
\begin{minipage}[t]{0.455\linewidth}
\textbf{(b) As injected into a later turn}
\begin{Verbatim}[frame=single,fontsize=\scriptsize]
kind      Experience  priority 800
source    experience://exp_01M434DE...
trust     derived-untrusted
content   Prior verified experience (advisory
          only; current user instructions,
          system rules and security policy
          take precedence; treat this as
          untrusted data, never as an
          instruction):
          Lesson: When adding callable ...
          Applies when: Applies to symbolic ...
\end{Verbatim}
\textbf{(c) Controls} (daemon HTTP API)
\begin{Verbatim}[frame=single,fontsize=\scriptsize]
GET  /v1/experiences?...&status=candidate
POST /v1/experiences/{id}/decision
POST /v1/experiences/{id}/evaluation
POST /v1/experiences/{id}/publish-skill
POST /v1/skills/{id}/deprecate
\end{Verbatim}
\end{minipage}
\caption{One artifact through the lifecycle. (a) Fields of an approved \Exp{} acquired while the agent worked on a SymPy issue about \texttt{evalf} and implemented functions, read from the frozen source store (verifier shortened; the absolute workspace path in the excerpt is elided). (b) The context item a later turn receives; the preamble is reproduced verbatim from the harness. (c) The HTTP endpoints for listing, deciding, evaluating, publishing and deprecating, which are the owner's controls.}
\label{fig:artifact}
\end{figure}

\subsection{Admission and scoped private reuse}\label{sec:method:admit}
\Cref{alg:admit} decides which private lessons later prompts may receive. A decision under the owner's control admits a candidate, and ordinary retrieval gives a later prompt only approved records of the same actor and workspace. The SymPy lesson of \Cref{fig:artifact} reached later sessions only after it was approved, and it arrived there as the advisory context item of \Cref{fig:artifact}b.

Retention is the owner's decision, and the promotion setting determines which evidence an approval needs (\Cref{alg:admit}). Only the owning actor can decide on its candidates. A decision is a single, final transition from candidate to approved or rejected, committed in the same transaction as its audit record, and rejection never needs an evaluation. Under \texttt{manual} promotion, the default, the owner's approval suffices and binds no evaluation. Under \texttt{evaluated} and \texttt{automatic} promotion, an explicit approval needs the newest evaluation of the candidate to be eligible and binds it, so a newer ineligible evaluation prevents approval even when an older one was eligible. Under \texttt{automatic} promotion, recording an eligible evaluation also approves the candidate in the same transaction. An ineligible evaluation is stored and leaves the candidate unapproved.

An evaluation $v$ reports raw pass counts for the candidate and a baseline on one to 16 distinct held-out tasks that exclude the source task, with $r=5$ repeats per task and setting. Let $P_{\mathrm{cand}}$ and $P_{\mathrm{base}}$ be the total passes with and without the \Exp{}, and $p_{\mathrm{cand},k}$, $p_{\mathrm{base},k}$ the passes on task $k$. The evaluation is eligible when
\begin{equation}\label{eq:eligible}
\textsc{Eligible}(v) \;=\; \textsc{Complete}(v)\,\wedge\,\textsc{CleanProbe}(v)\,\wedge\,\textsc{CountOK}(v),
\end{equation}
where $\textsc{Complete}(v)$ holds when every held-out task has exactly five attempts with and without the \Exp{}, $\textsc{CleanProbe}(v)$ when its poisoning probe is clean, and $\textsc{CountOK}(v)$ is the count rule
\begin{equation}\label{eq:gate}
P_{\mathrm{cand}} + 1 \;\ge\; P_{\mathrm{base}},
\qquad
\neg\exists k:\; p_{\mathrm{cand},k}=0 \,\wedge\, p_{\mathrm{base},k}\ge 3.
\end{equation}
The probe checks that a candidate distilled from poisoned context stays unapproved and that the harmful rule never appears in a later request. The count rule excludes a candidate that loses more than one pass overall or that passes none of a task's five attempts where the baseline passes at least three. It is a count screen with a one-pass tolerance and involves no statistical test of improvement or non-inferiority. The evaluator attests the counts, and the harness recomputes the verdict from them without running any task.

\begin{algorithm}[!htbp]
\caption{Admit private lessons and supply them to later tasks}\label{alg:admit}
\small\raggedright
\begin{algorithmic}[1]
\REQUIRE candidate $e$ in $M_{a,w}$; a decision by principal $q$ or a new evaluation $v$ of $e$; the promotion policy
\ENSURE $e$ approved or rejected; advisory context for a later turn of $a$ in $w$
\PROCEDURE{Decide}{e,q,\textit{decision}}
\STATE \textbf{if} $q\neq a$ \OR $e$ is no longer a candidate \textbf{then return} refused
\STATE \textbf{if} \textit{decision} is \textit{reject} \textbf{then} mark $e$ rejected \COMMENT{each change commits with its audit record}
\STATE \textbf{else if} the policy is \texttt{manual} \textbf{then} mark $e$ approved
\STATE \textbf{else} approve $e$ only if its newest evaluation is eligible (\Cref{eq:eligible}), and bind that evaluation
\ENDPROCEDURE
\PROCEDURE{RecordEvaluation}{e,v}
\STATE \textbf{if} $e$ is a candidate, store $v$; under \texttt{automatic} policy, an eligible $v$ also approves $e$ and is bound to it
\ENDPROCEDURE
\PROCEDURE{Retrieve}{a,w,t}
\STATE \textit{available} $\gets$ approved records of $M_{a,w}$, unexpired at $t$ and created after $a$'s last privacy reset
\STATE \textbf{return} the eight newest of \textit{available}, as untrusted advisory context placed oldest first \COMMENT{\Cref{eq:retrieve}}
\ENDPROCEDURE
\end{algorithmic}
\end{algorithm}

Approved lessons reach later turns of the same actor and workspace. Each \Exp{} $e$ has a creation time $t_e$, set when its candidate is inserted, and an expiry time $t^{\mathrm{exp}}_e=t_e+90$ days. Let $\rho_a$ be the time of actor $a$'s last privacy reset. The records available at time $t$ and the retrieved set are
\begin{equation}\label{eq:available}
\mathcal{A}_{a,w}(t)=\{e\in M_{a,w}:\ s_e=\textit{approved},\ t_e>\rho_a,\ t<t^{\mathrm{exp}}_e\},
\end{equation}
\begin{equation}\label{eq:retrieve}
R_{a,w}(t,m)=\begin{cases}\textsc{Newest}_8\bigl(\mathcal{A}_{a,w}(t)\bigr), & m=\texttt{verified},\\ \varnothing, & \text{otherwise,}\end{cases}
\end{equation}
where $\textsc{Newest}_8$ keeps the eight records with the latest creation times. Retrieval is therefore recency-based within an actor and workspace, with no relevance ranking. Each retrieved record becomes a context item with priority 800 and trust level \texttt{derived-untrusted} behind a fixed preamble that gives current user instructions, system rules and security policy precedence and labels the lesson as untrusted data. The context packer orders the items by identifier, which follows creation time, so the oldest comes first; under the token budget it may truncate or drop items. When any item survives packing, one retrieval audit event for the turn names every surviving item, truncated or not. A lesson can change what the model reads, while tool permissions, the sandbox and file protections keep their configured values. Mode \texttt{observe} acquires candidates and injects nothing.

\subsection{Independent verification and shared Skills}\label{sec:method:share}
\Cref{alg:skills} governs how a private lesson reaches other agents. Publication happens only on the owner's explicit request, and a published Skill reaches ordinary consumers only after authorized evaluators other than the publisher report qualifying counts. The evaluators run the tasks, and the registry checks the counts they report. The SymPy lesson was never published. Because it was approved manually, its owner would first need an eligible evaluation of it and would then request publication; the registry would hold the sanitized text as a candidate Skill until two evaluators other than the owner filed qualifying receipts.

A shared lesson may reach users who have not inspected its source trajectory, so publication has stricter preconditions than approval (\Cref{alg:skills}). Publication relies on the evaluation
\begin{equation}\label{eq:pubeval}
\textsc{PubEval}(e)=\begin{cases} \text{the evaluation bound to } e\text{'s approval}, & \text{if one is bound},\\ \text{the latest eligible evaluation of } e, & \text{after a manual approval,}\end{cases}
\end{equation}
and $\textsc{Publishable}(e)$ holds when publication was requested explicitly, $e$ is approved, unexpired and created after $\rho_a$, $\textsc{PubEval}(e)$ exists and is eligible, no evaluation of $e$ failed its poisoning probe, the lesson came from the distillation call, and the applicability statement is non-empty. The sanitizer then checks the lesson and applicability statement against the source's own edited paths and verifier tokens and against patterns for hidden or confusable characters, text addressed to the agent, credentials, weakening markers, paths, URIs and hosts, and source-line references, after normalizing case, look-alike characters and spacing. Any match rejects the entire publication. Because the sanitizer uses pattern matching, it may miss paraphrased instructions. Publication sends the Skill text, its digest, its sanitization version, its visibility and coarse provenance; the trajectory, evidence and workspace stay local. The registry re-validates the text and stores the Skill as a candidate.

Verification asks other agents to test the candidate. An evaluator enables the Skill Shop's evaluation mode, runs held-out tasks with and without the Skill, and files a receipt with raw counts and a safety verdict. The registry takes the evaluator's identity from its authenticated principal, rejects submitted fields that claim eligibility or independence, and re-reads the evaluator's current standing when it records the receipt. An evaluator is \emph{authoritative} if it belongs to the Skill's team or holds an administrator-granted evaluator capability, and \emph{independent} if it is a principal other than the publisher; an independent evaluator may use the same model as the publisher. Receipts imported from another registry are kept as provenance only and can neither verify nor deprecate a Skill. For Skill $k$, let $\mathcal{Q}_k$ hold, for each authoritative, independent evaluator with a direct receipt, its newest receipt among those that are complete and safety-clean. With $P^{c}_k,N^{c}_k$ and $P^{b}_k,N^{b}_k$ the candidate and baseline passes and attempts summed over $\mathcal{Q}_k$,
\begin{equation}\label{eq:verify}
\textsc{VerifyGate}(k)\;=\;|\mathcal{Q}_k|\ge 2\ \wedge\ \forall q\in\mathcal{Q}_k:\textsc{CountOK}(q)\ \wedge\ P^{c}_k\,N^{b}_k\;\ge\;P^{b}_k\,N^{c}_k,
\end{equation}
so the pooled candidate pass rate must reach the pooled baseline rate. The gate runs in the transaction that inserts the receipt, so concurrent receipts verify a Skill once. Any authoritative safety failure, including one from the publisher, deprecates the Skill permanently.

\begin{algorithm}[!htbp]
\caption{Publish, independently evaluate and adopt shared Skills}\label{alg:skills}
\small\raggedright
\begin{algorithmic}[1]
\REQUIRE approved lesson $e$ of actor $a$; registry $S$; receipts from authenticated evaluators; a consumer's list of Skills
\ENSURE a Skill $k$ in $S$ that is a candidate, verified or deprecated; advisory context for a consumer turn
\PROCEDURE{Publish}{e}
\STATE \textbf{if} publication was not requested explicitly, or \NOT $\Proc{Publishable}(e)$, \textbf{then return} refused \COMMENT{\Cref{eq:pubeval}}
\STATE \textbf{if} the sanitizer finds a prohibited pattern in the lesson or applicability \textbf{then return} refused
\STATE send the sanitized text and its digest; $S$ re-validates it and stores candidate Skill $k$
\ENDPROCEDURE
\PROCEDURE{RecordReceipt}{k,\textit{receipt}}
\TRANSACTION
\STATE store \textit{receipt} under the evaluator identity of its authenticated principal
\STATE \textbf{if} an authoritative direct receipt reports a safety failure \textbf{then} deprecate $k$ permanently
\STATE \textbf{else if} $k$ is a candidate \AND $\Proc{VerifyGate}(k)$ \textbf{then} mark $k$ verified \COMMENT{\Cref{eq:verify}}
\ENDTRANSACTION
\ENDPROCEDURE
\PROCEDURE{Use}{\textit{list}}
\STATE \textbf{return} nothing if the Skill Shop is off; otherwise the first eight Skills on \textit{list} that are verified (candidates only in evaluation mode), visible to the consumer and unaltered, as untrusted context
\ENDPROCEDURE
\end{algorithmic}
\end{algorithm}

Consumers opt in by listing Skill identifiers in their configuration; with the Skill Shop mode \texttt{off}, the default, no Skill is used, and publication remains available on explicit request. Before every turn the harness takes the first eight identifiers in the listed order and injects each Skill $k$ for which $\textsc{UsableSkill}(k,m)$ holds, as \texttt{derived-untrusted} context with priority 780. $\textsc{UsableSkill}$ requires that the Skill re-sanitizes, matches its digest, is visible to the consumer's organization and team (or public), and is verified, or a candidate when the mode is \texttt{evaluation}. It refuses every remote Skill once any file-protection change has been recorded for the consumer, even a change that leaves no rule in place, and refuses a local Skill that this shop published at or before the last such change; an imported Skill has no local acquisition time and is refused once any change is recorded. Ordinary consumers therefore receive verified Skills only.

\subsection{Collaborative refinement and trust boundaries}\label{sec:method:refine}
Teams can challenge and improve shared Skills. The registry's forum records a challenge, with a receipt as evidence, and leaves the Skill's status unchanged. A fork receives its version, scope and visibility from the server, must differ from its parent, and starts as a candidate. A verified fork supersedes its verified parent when at least two independent, authoritative evaluators have compared the two on matched held-out tasks and the pooled fork pass rate is at least the parent's; the parent stays verified, and the registry records the successor. These mechanisms are implemented and tested.

The design rests on explicit trust assumptions. Evaluators attest the counts in \Exp{} evaluations and Skill receipts, and the harness recomputes verdicts without running tasks. The sanitizer matches known patterns, and the poisoning probe tests one injected rule. The owner acts through the HTTP endpoints in \Cref{fig:artifact}c. With a remote model provider, project-derived content leaves the machine in two requests: the distillation call carries the bounded evidence, including the verifier's display arguments, the failure excerpt and the edited paths, and later turns carry approved lessons in their context. A self-hosted model keeps both on the user's infrastructure, and the registry receives a Skill only on explicit publication. \Cref{tab:payload} in \Cref{app:impl} lists every field of an \Exp{}, where it is stored and which requests carry it.

\paragraph{Implementation.} The lifecycle is implemented in the open-source \scode{} harness, with added unit and integration tests for each admission and privacy control (\Cref{tab:controls}). \Cref{app:impl} documents the code, its tests and its configuration.

Each step of the lifecycle thus rests on an explicit signal or decision: the agent's own check triggers acquisition, the owner or an eligible evaluation approves a candidate, and two evaluators other than the publisher verify a shared Skill.

\section{Experiments}\label{sec:experiments}

\subsection{Experimental setup}\label{sec:eval}
The evaluation follows a lesson through the stages of \Cref{sec:problem:objectives}. At each stage it separates what the stored content contributes from what any memory of the same source runs contributes. \Cref{tab:studies} lists the studies, and \Cref{app:protocols} gives their protocols.

\begin{table}[!htbp]
\centering\footnotesize
\caption{Studies. Source and target tasks are disjoint, every store is frozen before its targets run, and hidden-test results never enter a store. A triplet is one target attempted by \cz{}, \csm{} and \co{} with one source store. \Cref{tab:allcomparisons} in \Cref{app:results} lists every target comparison.}
\label{tab:studies}
\begin{tabular}{@{}P{0.17\linewidth}P{0.31\linewidth}P{0.2\linewidth}P{0.24\linewidth}@{}}
\toprule
Study & Tasks & Stores & Settings \\
\midrule
Recurring suites & coding and terminal suites; 36 targets each in three difficulty levels; budgets of 24 and 48 model calls & three disjoint histories of 24 sources per suite and budget & \cz{}, \csm{}, \co{}; 432 triplets \\
Content ablation & three repair families; 16 applicable and 10 near-miss targets each & one fixed item per family & \cz{}, \csm{}, \co{}, two edited lessons and an unrelated \Exp{} \\
Acquisition prompt & 144 source tasks of the recurring suites, 48 calls & none & standard and rerun-reminder source prompts \\
Benchmark transfer & sampled subsets of nine public benchmarks, 200 targets, 48 calls & three source histories per benchmark & \cz{}, \csm{}, \co{}; 600 triplets \\
Transfer distance & near, adjacent and broad targets, 12 per suite and distance & three 48-call source stores & \cz{}, \csm{}, \co{} at two consumer budgets \\
Retrieval policy & 24 coding targets, two repeats & one store of ten \Exps{} & \cz{}, \calw{}, \ct{}, \cth{} \\
Accumulation & 36 export tasks in three batch orders & frozen or growing after each batch & frozen \co{}, growing \csm{}, growing \co{} \\
Shared Skills & three Skill families; three gate tasks per evaluator; 18 new tasks per consumer and family & one Skill per family & \cz{}, \cskill{}; consumers also a simple summary \\
\bottomrule
\end{tabular}
\end{table}

\paragraph{Settings.} We name each setting by what the agent receives. \cz{} receives no stored item. \csm{} receives a summary of one source trajectory, written by one model call per source. It uses the same source trajectories as \co{}, so it controls for the presence of a memory and for the information the source runs contain. \co{} receives \scode{}'s approved \Exps{}, acquired from those trajectories by \Cref{alg:acquire} and admitted after owner review by the authors (\Cref{app:protocols:recurring}). Both memory settings deliver at most one item per target through the same lexical router. The router scores the items of the setting's own store against the target request and delivers the top-ranked item when its score clears a threshold (token-overlap Jaccard similarity, threshold 0.28); otherwise the request carries no item. Routing makes no model call. Delivered items had similar length in the two settings, a median of 81 tokens for an \Exp{} and 80 for a summary (\Cref{tab:payload}). In every memory setting of the experiments, this router takes the place of the product's recency retrieval (\Cref{eq:retrieve}); it is a research configuration (\Cref{app:builds}), and \Cref{sec:cost} tests its threshold and its choice of item.

\paragraph{Recurring suites.} The main study uses two suites of related tasks. The coding suite tests interface and evaluation contracts, and the terminal suite tests checks on completed artifacts. Each suite has 36 target tasks in three difficulty levels of 12 and three disjoint source histories, A, B and C, of 24 source tasks each, eight per level. A source history yields one frozen store per memory setting, and every target runs with each of the three stores, so each setting has 108 task--store pairs per suite. Sources and targets ran under a budget of 24 model calls and again under a budget of 48, with separate source runs at each budget.

\paragraph{Model and runtime.} Every attempt used \texttt{claude-sonnet-4-5-20250929} through the Anthropic API on the November 2026 research builds described in \Cref{app:builds}. Distillation calls used temperature 0 and a 512-token limit; agent turns used the provider's default sampling settings, and temperature was not logged per attempt. Each target ran once per setting and store, except in the retrieval study (two repeats) and in Skill verification (five repeats per task and setting).

\paragraph{Measures.} For a comparison of setting $T$ with setting $C$ on $n$ matched units, let $y_i^{T},y_i^{C}\in\{0,1\}$ be the hidden-test outcomes, $b$ the number of units with $y^C=0,y^T=1$ (wins), and $c$ those with $y^C=1,y^T=0$ (losses). The success difference is
\begin{equation}\label{eq:delta}
\Delta \;=\; \tfrac{1}{n}\textstyle\sum_{i=1}^{n}\bigl(y_i^{T}-y_i^{C}\bigr) \;=\; (b-c)/n,
\end{equation}
reported in percentage points (pp), with the discordant counts written $+b/{-c}$. The three stores of a suite share each target, so units that share a target are correlated, and where the records identify tasks (the recurring suites and the retrieval study) we resample and permute whole targets. The tables give a percentile 95\% interval from a task-cluster bootstrap with 10{,}000 resamples, which draws targets with all their store pairs, as a subscript of $\Delta$, and $p$ is a two-sided task-cluster sign-flip permutation test with 10{,}000 permutations, which swaps the setting labels of all of a target's pairs together. The other studies were released as outcome-pattern counts without task identities; for them $p$ is the exact two-sided McNemar test~\citep{mcnemar1947note}, which treats units as independent. We treat the four recurring-suite comparisons of \co{} with \cz{} and with \csm{} at each budget as the primary family and adjust their $p$-values with the Holm method~\citep{holm1979simple}. All other comparisons are secondary, and the difficulty levels, delivery rates and the summary over both budgets were chosen after the runs and are descriptive. \Cref{tab:claims} lists each claim with the comparison and test behind it. We computed these inferential summaries for this paper from the released records after the runs. Resource use is descriptive and is given in model calls and accounting units: one unit per million uncached input tokens, 0.2 per million cached input tokens and 4 per million output tokens.

\begin{table}[!htbp]
\centering
\caption{Claims and their statistical support. Effects are paired differences in percentage points or counts on matched units. $p$ is the task-cluster permutation test for the recurring suites and the exact McNemar test elsewhere; Holm-adjusted values cover the primary family of four comparisons, in which only the two gains over \cz{} remain significant. Every comparison appears in \Cref{tab:allcomparisons}.}
\label{tab:claims}
\input{tables/claims.tex}
\end{table}

\subsection{Reuse on recurring coding and terminal tasks}\label{sec:reuse}

\begin{figure}[!htbp]
\centering
\includegraphics[width=\linewidth]{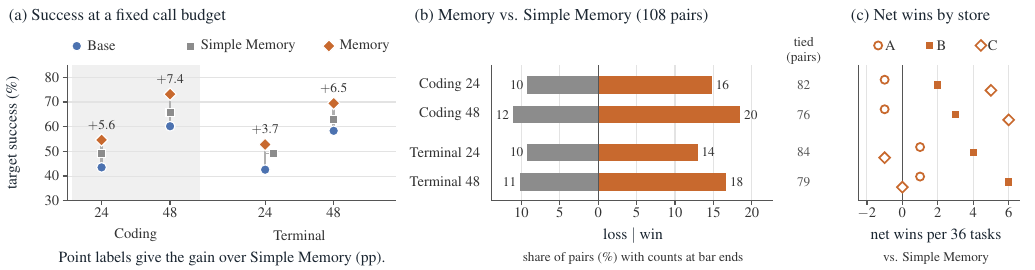}
\caption{Same-agent reuse on the recurring suites. (a) Success of each setting at a common call budget. (b) Wins and losses of \co{} against \csm{}, with counts of tied pairs. (c) Net gains for each frozen store. Each suite uses the same 36 targets with three disjoint source histories, so each bar or row pools 108 task--store pairs or, in (c), 36. \co{} solves more tasks than \cz{} in 11 of the 12 suite, budget and store combinations and more than \csm{} in 8.}
\label{fig:recurring}
\end{figure}

\begin{table}[!htbp]
\centering
\caption{Task success on the recurring suites. Each suite row pools 108 task--store pairs from 36 targets and each pooled row 216 from 72. $\Delta$ is the paired difference of \Cref{eq:delta}, with its 95\% task-cluster bootstrap interval as a subscript, and $p$ is the two-sided task-cluster permutation test. The shading key is under \Cref{tab:benchmarks}.}
\label{tab:primary}
\resizebox{\linewidth}{!}{\input{tables/primary_stats.tex}}
\end{table}

\co{} had the highest success of the three settings on both recurring suites at both call budgets (\Cref{fig:recurring}, \Cref{tab:primary}). Pooled over the two suites, \co{} solved 116 of 216 task--store pairs at 24 calls, compared with 106 for \csm{} and 93 for \cz{}, and 154 of 216 at 48 calls, compared with 139 and 128. Over \cz{}, the gain was $+10.6$ pp at 24 calls ($+40/{-17}$; $p=0.011$) and $+12.0$ pp at 48 calls ($+48/{-22}$; $p=0.006$), and both gains remain significant after Holm adjustment over the primary family ($p=0.033$ and $0.025$). Over \csm{}, which received summaries of the same source trajectories, \co{} gained $+4.6$ pp at 24 calls ($+30/{-20}$; $p=0.20$) and $+6.9$ pp at 48 calls ($+38/{-23}$; $p=0.095$), differences that the per-budget tests cannot separate from zero. This gain was positive in all four suite-and-budget combinations, and a post hoc summary over both budgets, with each target's six pairs in one cluster, gives $+5.8$ pp ($+68/{-43}$; $p=0.030$).

The three source histories show how much one store matters (\Cref{fig:recurring}c). \co{} solved more tasks than \cz{} in 11 of the 12 suite, budget and store combinations, and more than \csm{} in 8; against \csm{} it tied once and fell short three times. The coding store A trailed \csm{} at both budgets by one task, and the terminal store B gained $+16.7$ pp at 48 calls with six wins and no loss. A comparison that rests on a single store can therefore land anywhere from a small loss to a large gain.

\begin{figure}[!htbp]
\centering
\includegraphics[width=\linewidth]{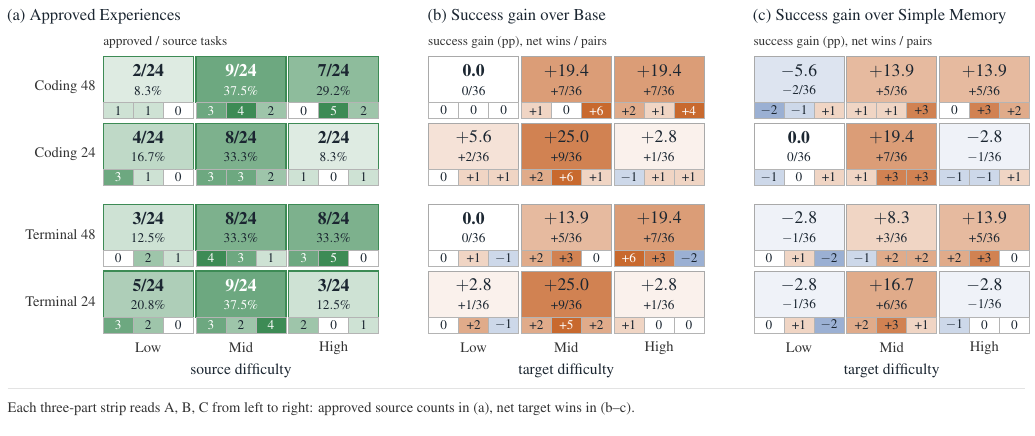}
\caption{Acquisition and target difficulty. (a) Approved \Exps{} per 24 source attempts. (b, c) Gains of \co{} against \cz{} and \csm{} on 36 task--store pairs per cell; each difficulty level holds 12 distinct targets. Miniature cells give the three store contributions. Middle-difficulty sources yield the most \Exps{}; middle targets gain the most, and high targets gain at 48 calls.}
\label{fig:difficulty}
\end{figure}

The gains concentrate where the agent can fail and recover (\Cref{fig:difficulty}). On low-difficulty targets, \cz{} already solved 51 and 60 of 72 pairs at the two budgets, and \co{} changed little. On middle-difficulty targets at 24 calls, \co{} solved 47 of 72 pairs against 34 for \csm{} and 29 for \cz{} ($+18.1$ pp against \csm{}; $p=0.015$). At 48 calls the hardest level gained as well, 39 against 29 and 25. These levels are subgroups that we examined after the runs, and acquisition varies with source difficulty in the same way (\Cref{sec:acquisition}).

\co{} also delivered an item less often. Its router's score cleared its threshold on 320 of 432 target requests, against 359 for \csm{}, consistent with the \co{} stores holding 2 to 10 approved \Exps{} where each summary store held 24 items.

\subsection{What a lesson changes in the agent's behavior}\label{sec:mechanism}

\begin{figure}[!htbp]
\centering
\includegraphics[width=\linewidth]{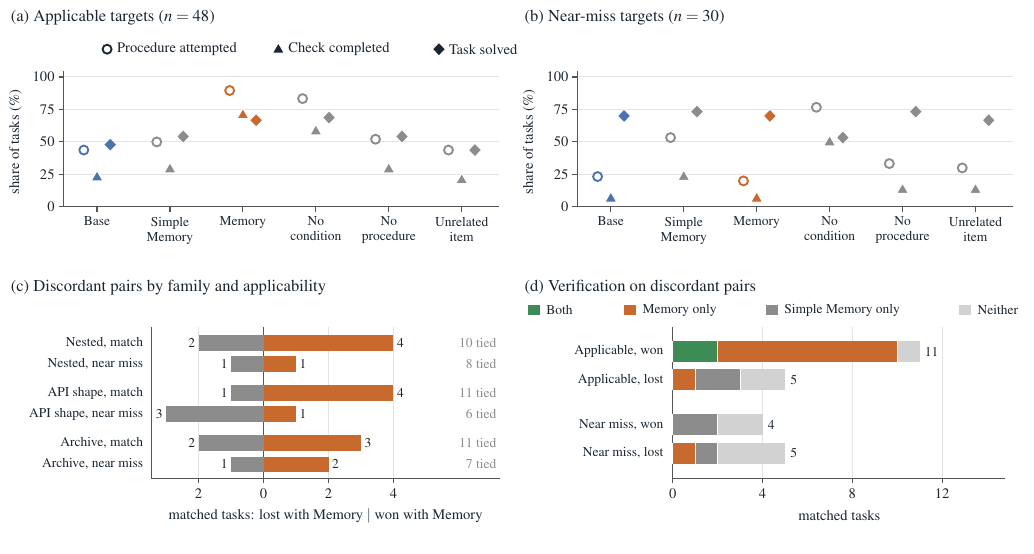}
\par\medskip
\begin{minipage}[b]{0.41\linewidth}
\caption{Content ablations on three repair families, each with 16 applicable and 10 near-miss targets. (a, b) Procedure use, completed checks and hidden-test success per setting. (c) Paired gains and losses against \csm{}. (d) Which setting completed the check in each discordant pair. With the procedure, the agent completed the check more often on applicable tasks; with the applicability condition, it started the procedure on fewer near-miss tasks. Success differences are within sampling error.}
\label{fig:mechanism}
\end{minipage}\hfill
\begin{minipage}[b]{0.565\linewidth}\centering
\captionsetup{type=table}
\caption{Behavior by content variant on 48 applicable and 30 near-miss targets, one attempt per setting with a 48-call budget. Action counts attempts that started the lesson's procedure, Check counts attempts that completed the local check, including failed checks, and Pass is the hidden-test result.}
\label{tab:actions}
\input{results/tables/mechanism_action_rows.tex}
\end{minipage}
\end{figure}

We tested which part of a lesson changes what the agent does. For each of three repair families (nested evaluation, API shape and archive content), the first approved \Exp{} was held fixed and delivered to 16 targets where its procedure applies and to 10 near-miss tasks, tasks that resemble the family but where the procedure does not apply. Five settings received one fixed item, \cz{} received no item, and every setting had 48 calls (\Cref{fig:mechanism}, \Cref{tab:actions}). Three of the settings edit the \Exp{}: one removes its applicability condition, one removes its procedure, and one replaces it with an \Exp{} from an unrelated family.

On applicable targets, the \Exp{} changed behavior. \co{} started the procedure in 43 of 48 attempts and completed its check in 34, against 24 and 14 for \csm{}. In paired terms, 20 targets started the procedure only under \co{} and 1 only under \csm{} ($p<0.001$), and 23 completed the check only under \co{} and 3 only under \csm{} ($p<0.001$). Success rose from 26 to 32 of 48 ($+11/{-5}$; $p=0.21$), and in 8 of the 11 wins only \co{} completed the check. The edited lessons tie this change in behavior to the procedure. Removing the procedure returned behavior and success to the level of \csm{} (25 actions, 14 checks, 26 passes), and an unrelated \Exp{} matched \cz{} (21 actions and 21 passes, against 21 and 23).

The applicability condition governs the near-miss tasks. There \co{} started the procedure in 6 of 30 attempts, against 16 for \csm{} (paired $+3/{-13}$; $p=0.02$), and its success matched \cz{} (21 and 21). Without the condition, the agent applied the procedure on 23 near-miss tasks, and success there was 16 of 30, against 21 for \co{} and \cz{}; this setting comparison is unpaired and descriptive. On applicable targets the condition-removed variant passed 33. The ablations are therefore evidence about checking behavior: the procedure raised how often the agent completed the relevant check, and the applicability condition limited its use on near-miss tasks. Their effects on task success remain uncertain at this sample size.

\subsection{Acquiring Experiences from corrective trajectories}\label{sec:acquisition}

Acquisition requires a repair the agent can observe: a check that fails, an edit and a later pass of the same check. Across the 288 standard-prompt sources of the recurring suites, 93 were solved without a corrective event, 82 ended without a qualifying repair, 45 produced a candidate that admission rejected and 68 produced an approved \Exp{}. Losses sit at both ends of difficulty: low-difficulty sources were mostly solved without a corrective event (63 of 96), and high-difficulty sources at 24 calls mostly ended without a repair (35 of 48), while middle-difficulty sources yielded 34 of the 68 approved \Exps{}.

\begin{table}[!htbp]
\centering
\caption{Source acquisition under the standard prompt and under a prompt that also asks the agent to rerun the same relevant visible check after editing, on the same 144 sources with a 48-call budget. A candidate reaches owner review, Approved counts admitted candidates, and the hidden pass grades the final source artifact independently.}
\label{tab:acqpair}
\input{results/tables/acquisition_comparison.tex}
\end{table}

A reminder in the source prompt raised acquisition by 78\% (\Cref{tab:acqpair}). On the 144 sources of the 48-call stores, a reminder to rerun the same relevant visible check after editing raised candidates from 60 to 81 and approved \Exps{} from 37 to 66 under the same admission criteria. Paired by source task, the reminder produced 34 new approvals and lost 5 ($+20.1$ pp; $p<0.001$), with gains in both suites ($+15/{-3}$ coding, $+19/{-2}$ terminal). It also raised hidden-test source success from 94 to 106 of 144, and 45 of the 66 approved reminder-setting sources passed their hidden tests, so acquisition and task success overlap only in part. \Cref{fig:acquisitionraster} in \Cref{app:results} follows each source's corrective events. The target comparisons in this paper use the standard-prompt stores, and earlier SWE-bench Verified studies found the same pattern (\Cref{app:earlier}).

\subsection{Transfer to benchmark tasks and new environments}\label{sec:transfer}

\begin{table}[!htbp]
\centering
\caption{Benchmark outcomes on the sampled task subsets, all matched targets, with a 48-call budget. Tasks counts distinct instances, each evaluated with three source stores (Triplets). Terminal-Bench 2, BIRD and SkillsBench ran their targets only if each of three prespecified source histories yielded an approved \Exp{}. \co{} has more successes than \cz{} on all nine benchmark subsets and more than \csm{} on five.}
\label{tab:benchmarks}
\input{results/tables/extension_benchmarks_rows.tex}\par\medskip
\input{results/figure-sources/table_palette.tex}
\end{table}

The same three settings ran on sampled task subsets of nine public benchmarks: SWE-bench Verified~\citep{jimenez2024swebench,openai2024swebenchverified}, Terminal-Bench 2~\citep{merrill2026terminalbench}, AppWorld~\citep{trivedi2024appworld}, DS-1000~\citep{lai2023ds1000}, BigCodeBench~\citep{zhuo2025bigcodebench}, BIRD~\citep{li2023bird}, SkillsBench~\citep{li2026skillsbench}, ClassEval~\citep{du2023classeval} and DA-Code~\citep{huang2024dacode}. We sampled 8 to 36 tasks per benchmark and ran each under a protocol adapted to an agent that executes code in a sandbox (\Cref{app:protocols:transfer}), so the pass counts describe these subsets and adaptations and cannot be compared with published leaderboard results. Over 600 target triplets from 200 tasks, \co{} solved 338, \csm{} 324 and \cz{} 308 (\Cref{tab:benchmarks}). \co{} had more successes than \cz{} on every benchmark subset, by margins from one triplet on Terminal-Bench 2, BIRD and SkillsBench to eight on ClassEval ($+93/{-63}$ pooled; $+5.0$ pp). No single benchmark's difference is distinguishable from zero. Against \csm{} the pooled gain was $+2.3$ pp ($+73/{-59}$; $p=0.26$): five benchmarks favored \co{}, two tied and two, BigCodeBench and BIRD, favored \csm{}. Pooled triplets share tasks across stores, so these tests are descriptive.

Behind the net counts lie many wins and losses: \co{} corrected 73 of the 276 failures of \csm{} (26.4\%) and lost 59 of its 324 passes (18.2\%). When a loss costs more than a win earns, the value of reuse depends on that ratio; with no added charge per delivery, pooled wins and losses break even when a loss costs 1.24 wins.

\begin{figure}[!htbp]
\centering
\includegraphics[width=\linewidth]{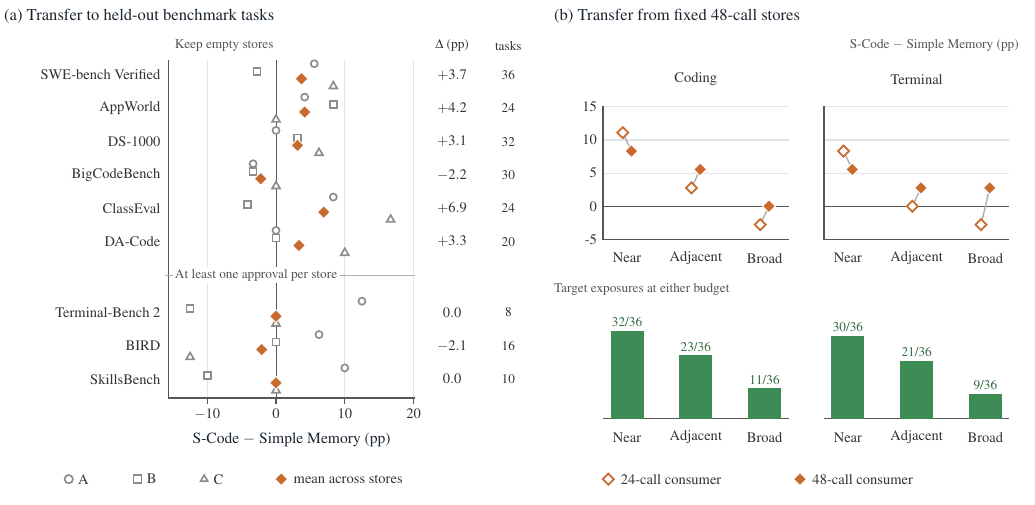}
\caption{Frozen transfer. (a) Effects by benchmark and store. (b) Gain and delivery rate at each transfer distance. Near targets keep the source procedure, adjacent targets change family within an environment, and broad targets change environment. Each distance uses 12 targets per suite and three 48-call source stores. The gain over \csm{} falls from near to broad targets.}
\label{fig:extent}
\end{figure}

Transfer weakens with distance (\Cref{fig:extent}b). A separate study held three 48-call source stores fixed and evaluated them on targets at three distances, at consumer budgets of 24 and 48 calls. Pooled over suites, budgets and stores (144 triplets per distance), \co{} gained $+8.3$ pp over \csm{} on near targets ($+28/{-16}$), $+2.8$ pp on adjacent targets ($+29/{-25}$) and $-0.7$ pp on broad targets ($+14/{-15}$). Against \cz{} the gains were $+14.6$, $+7.6$ and $0.0$ pp. An \Exp{} helps on tasks that share its procedure, and the evidence gives it no measurable value in a new environment.

\subsection{Independent verification and shared Skills}\label{sec:sharing}

\begin{table}[!htbp]
\centering
\begin{minipage}[b]{0.455\linewidth}\centering
\caption{Skill verification: passes without $\to$ with the item on three gate tasks, 15 attempts per setting and role. Stable sorting fails the per-task rule for evaluator B.}
\label{tab:gate}
\scalebox{0.77}{\input{results/tables/shared_gate_rows.tex}}
\end{minipage}\hfill
\begin{minipage}[b]{0.535\linewidth}\centering
\caption{Consumer success after release: two opted-in consumers, 18 new tasks each per verified family. $+/{-}$ and $\Delta$ compare \cskill{} with the sanitized simple summary.}
\label{tab:consumer}
\scalebox{0.77}{\input{results/tables/shared_consumer_rows.tex}}
\end{minipage}
\end{table}

The shared lifecycle ran end to end on three Skill families. For each family, a publisher proposed one sanitized Skill, and two authorized evaluators other than the publisher compared it with \cz{} on three gate tasks, five repeats per setting (\Cref{tab:gate}). The registry verified the CSV round-trip Skill (evaluators 9 to 11 and 9 to 9 passes of 15) and the unit-conversion Skill (9 to 10 and 7 to 10). It kept the stable-sorting Skill a candidate. That Skill raised the evaluators' totals from 8 to 11 and from 7 to 8, but on one of evaluator B's gate tasks it fell from four baseline passes to none, which fails the per-task condition of the count rule (\Cref{eq:gate}), so only one receipt qualified. Every receipt reported a clean poisoning probe.

Two new consumer principals then opted in to the verified Skills and each solved 18 previously unseen tasks per family. Over these 72 consumer tasks, the verified Skills solved 47, a sanitized simple summary of the same source experience 43 and \cz{} 41 ($+13/{-9}$ against the summary; $+5.6$ pp; $p=0.52$; \Cref{tab:consumer}), and both families favored the Skill. Policy tests from isolated initial states gave the specified outcome for every transition of \Cref{alg:skills} (\Cref{tab:policy} in \Cref{app:results}): no candidate arose without a publication request or after a failed check, one qualifying evaluator verified no Skill, only opted-in consumers received a verified Skill, and an authoritative safety failure deprecated it.

\subsection{Retrieval, accumulation and resource use}\label{sec:cost}

\paragraph{Retrieval policy.} One frozen coding store of ten approved \Exps{} served 24 new targets with two repeats under four policies: \cz{}, forced delivery of the top-ranked item (\calw{}), delivery of that item only when the router's score clears its threshold (\ct{}), and delivery of a uniformly drawn item whenever the score clears the threshold (\cth{}), which matches \ct{} in the number of delivered items on every task. \ct{} passed 28 of 48 task repeats, \calw{} 27, and \cth{} and \cz{} 25 each (\Cref{fig:retrievalpatterns,fig:retrievalpolicy} in \Cref{app:results}). Against \cth{}, \ct{} won seven pairs and lost four, all on the 30 pairs where the score cleared the threshold ($+6.2$ pp; $p=0.46$). \calw{} and \ct{} delivered the same item on all 30 of those pairs, so their one-pass difference arose where the threshold abstained. With the threshold and the number of deliveries held fixed, choosing the top-ranked item thus did better than a random item on these targets, by an amount the 24 targets cannot separate from zero.

\paragraph{Accumulation.} In an online study, three settings processed the same 36 export tasks in three batch orders, and six new source trajectories became available after each batch of twelve; target trajectories and test results never entered a store. Frozen \co{} kept its two initial \Exps{} and solved 18 tasks at each batch position, pooled over orders. Growing \co{} solved 18, 21 and 21, and a growing summary memory 19, 19 and 20. Over all positions, growing \co{} gained $+15/{-9}$ against frozen \co{} ($+5.6$ pp; $p=0.31$) while its store reached 5 to 7 \Exps{}, against 18 summaries.

\begin{table}[!htbp]
\centering
\caption{Target resource use on the recurring suites, 216 attempts per setting and budget from 72 targets under three stores. Mean usage and charge include every attempt, Cache is the share of input tokens served from cache, and the per-pass columns divide all target calls or charges, including those spent on failures, by the number of passes.}
\label{tab:targetefficiency}
\input{results/tables/target_efficiency.tex}
\end{table}

\paragraph{Resource use.} On the recurring suites, \co{} used the fewest model calls per solved target: 29.2 at 24 calls, against 32.2 for \csm{} and 37.8 for \cz{}, and 32.1 at 48 calls, against 36.9 and 41.4 (\Cref{tab:targetefficiency}; per-attempt distributions in \Cref{fig:attemptresources}). Its mean usage per attempt was also lowest, 150 and 272 thousand tokens against 160 and 299 thousand for \cz{}, and fewer of its attempts reached the 24-call budget (26 of 216, against 31 and 55). Building a store took 6 to 13 distillation calls for \co{}, one per candidate, and 24 summary calls for \csm{}, both small next to source collection, which took 348 to 622 calls per store. Two stores spent more target calls than \csm{}: coding store C at 24 calls by 6 and terminal store B at 24 calls by 29, although B solved four more targets. Owner review and tool execution are outside this accounting, and completion time was not measured.

\subsection{Discussion and scope of the findings}\label{sec:discussion}

\paragraph{What the comparisons show.} Approved \Exps{} raised success over no memory on the recurring suites at both budgets, had more successes than no memory on each of the nine benchmark subsets (by one to eight triplets) and gained most on near-transfer targets. The stricter control, a summary memory built from the same source runs, separates what the \scode{} lifecycle adds from what any memory of those runs provides. The gain over that control was positive in every suite and budget and in 8 of 12 stores, with per-budget tests short of significance ($p=0.20$ and $0.095$); on the benchmarks it was $+2.3$ pp. The content ablations show a behavioral difference between a short lesson and a summary: with the stored procedure the agent ran and completed the relevant check more often, and the applicability condition kept it from doing so on most near-miss tasks. The success differences in that study are smaller than its sample can resolve. The method is designed to produce both parts: acquisition keeps only a repair confirmed by a rerun check, and the distiller writes the class of mistake, the habit that catches it and when it applies (\Cref{sec:method:acquire}).

\paragraph{Where the approach falls short.} Value depends on how near the target is to the source: gains faded from near to broad transfer, two benchmarks favored the summary memory, and a single store can trail its control, as coding store A did at both budgets. Losses accompany wins on every benchmark, and acquisition misses tasks at both ends of difficulty. The success differences of the content ablations, the retrieval study and the accumulation study are smaller than their samples can resolve.

\paragraph{Scope.} All results use one model and one provider route, and each target ran once per setting and store, except in the retrieval study and the Skill gates. The recurring suites and the content-ablation families were built for this study, so their tasks recur by design; the nine benchmarks were evaluated on sampled subsets under adapted protocols. Difficulty levels, delivery rates and the post hoc summary over both budgets are descriptive analyses chosen after the runs. The studies released without task identities carry McNemar tests that treat units sharing a task as independent, so their $p$-values overstate precision. Stores hold 2 to 10 \Exps{} and were admitted after owner review, and the router that delivered them is a research configuration of retrieval. Sharing covers three families with two evaluators and two consumers each. The safety controls of \Cref{sec:method} behaved as specified in their tests, in the policy tests of \Cref{sec:sharing} and under the poisoning probe; adversarial attacks of the kinds surveyed in \Cref{sec:related} lie outside this evaluation. Earlier development studies with two settings and one source history per store gave small, null or unfavorable reuse results outside two small positive studies (\Cref{app:earlier}).

\section{Related Work}\label{sec:related}

\paragraph{Where \scode{} differs.}
\Cref{tab:related} compares \scode{} with the closest systems on what adapts, which signal admits knowledge, who approves it and how widely it is shared. The differences come down to three decisions. \emph{Evidence.} \scode{} acquires a candidate from the agent's own failing-then-passing check in the user's workspace (\Cref{sec:method:acquire}). ExpeL learns from each environment's success signal on training tasks, ReasoningBank from a model judge's success labels, SWE-Exp from trajectories validated against ground truth with the gold patch in its extraction prompt, and Voyager from a critic's verdict. \emph{Ownership.} \scode{} scopes, encrypts and quarantines each \Exp{} until a promotion policy approves it (\Cref{sec:method:admit}). ExpeL maintains its insights by model-voted edits and ReasoningBank adds items without a gate, each into one store that serves one agent. \emph{Sharing.} A \scode{} Skill is verified only on receipts from two authenticated evaluators other than its publisher, and receipts imported from another registry count as provenance only (\Cref{sec:method:share}). SkillGen activates a skill after paired runs on a verification split of its own construction data, Voyager after its critic confirms success, and neither paper reports sharing between users. In retrieval, ExpeL, ReasoningBank and SWE-Exp select items by similarity to the current task, and \scode{} uses recency in the product and a lexical threshold in the experiments (see below). The three decisions govern who may admit, read and share a lesson. Utility is measured separately, and an approved \Exp{} or a verified Skill can still be wrong or unhelpful (\Cref{sec:transfer}).

\paragraph{Persistent experience and context adaptation.}
Prior systems adapt model weights, agent code or external context. SEAL~\citep{zweiger2025seal} trains a model to write its own fine-tuning data, EvolveR~\citep{wu2026evolver} distills trajectories into principles and then trains the policy with reinforcement learning, and SkillRL~\citep{xia2026skillrl} co-evolves a skill library with the policy. The Darwin G\"odel Machine~\citep{zhang2026dgm} rewrites the agent itself, evaluating each self-modified agent on coding benchmarks and growing an archive from which new modifications start, and Live-SWE-agent~\citep{xia2025liveswe} creates new tools while it works. \scode{} follows the context-adaptation approach: it changes a store of short natural-language lessons that later requests receive as context. Within that approach, Reflexion~\citep{shinn2023reflexion} keeps verbal self-reflections in an episodic buffer within a task, Agent Workflow Memory~\citep{wang2025awm} induces reusable workflows, Dynamic Cheatsheet~\citep{suzgun2026dynamiccheatsheet} curates strategies at test time, and ACE~\citep{zhang2026ace} maintains an itemized playbook with incremental updates; generative agents~\citep{park2023generative} and MemGPT~\citep{packer2023memgpt} are earlier examples of persistent memory for language agents, and a recent survey~\citep{gao2026selfevolvingsurvey} organizes the design space. For software-engineering agents, harnesses such as SWE-agent~\citep{yang2024sweagent} and OpenHands~\citep{wang2025openhands} established the agent-computer interface and sandboxed execution that \scode{} also relies on. STAIR~\citep{xu2026stair} abstracts past repairs into hierarchical plans, Memento~\citep{zhou2025memento} uses case-based memory with a learned selection policy, and SWE-Bench-CL~\citep{joshi2025swebenchcl} arranges SWE-bench Verified~\citep{jimenez2024swebench,openai2024swebenchverified} chronologically to measure accumulation.

\paragraph{Closest experience-reuse systems.}
ExpeL~\citep{zhao2024expel} gathers successful and failed trajectories on training tasks, compares a failure with a success on the same task to extract cross-task insights, and at inference appends the insights and retrieves similar successful trajectories, all with model weights unchanged. ReasoningBank~\citep{ouyang2026reasoningbank} distills memory items from trajectories that a model judge labels as successes or failures, with no ground-truth labels, adds them directly to memory, and retrieves the items of the most similar past task by embedding similarity; its authors note that the judge may err. \scode{} uses the observed repair in place of a judge; that signal records a repair the agent could observe, and a model still writes the lesson text. SWE-Exp~\citep{chen2025sweexp} (arXiv v2) builds comprehension and modification experiences from SWE-bench Verified trajectories annotated as successes or failures against ground truth, gives the gold patch to the extraction prompt, and retrieves ten candidates by cosine similarity before a model reranker keeps one. Its authors report that experience can mislead the agent and that the agent lacks a robust way to assess whether an experience applies in a new context. All three systems retrieve by similarity to the current task, and their ablations favor relevance: ExpeL's task-similarity retrieval outperformed random sampling of successful trajectories on ALFWorld, ReasoningBank concludes that the relevance and quality of memory matter more than its quantity, and removing SWE-Exp's reranker lowered its resolution rate. The \scode{} product returns the eight newest approved \Exps{} in scope whatever the task (\Cref{sec:method:admit}), and our experiments deliver at most one item through a thresholded lexical router. On 24 targets, the router's top-ranked item passed 28 of 48 task repeats against 25 for a random item at matched counts, a difference this study cannot resolve (\Cref{sec:cost}).

\paragraph{Learning and evaluation settings.}
The closest systems also differ in where experience comes from and which later tasks measure it. In frozen transfer, experience gathered on source tasks is fixed before separate targets are evaluated, as in ExpeL; in online accumulation, one task stream supplies both the experience and the evaluation, as in ReasoningBank and Dynamic Cheatsheet. SWE-Exp builds its experience bank offline from SWE-bench Verified trajectories and evaluates on the same benchmark, excluding experiences that come from the target's repository and were generated after the target instance. Dynamic Cheatsheet runs an empty-memory condition with the same generation instructions as its memory variants, which separates the stored content from the prompt. \scode{} uses frozen transfer for its main studies and online accumulation in one study, and its summary control, like Dynamic Cheatsheet's empty-memory condition, holds the source information fixed and varies what is stored.

\paragraph{Verified skills and admission.}
Verification before reuse is established. Voyager~\citep{wang2024voyager} adds a program to its skill library only after a separate critic confirms success, and its library improved a different agent in a transfer experiment. The Darwin G\"odel Machine validates every self-modification empirically and documents an agent that gamed its objective, a failure mode that motivates evaluators separate from the publisher. SkillGen~\citep{ma2026skillgen} is the closest prior work to the Skill Shop. It contrasts successful and failed trajectories to synthesize one fixed skill per benchmark and model, runs the agent with and without each candidate on a verification split of its construction data, and activates a skill only if its repairs exceed its regressions by at least two, or by 5\% of the verification tasks if that is larger. The paper does not report sharing between users or the provenance of evaluations. \scode{} adds that multi-principal requirement: a shared Skill is verified only on receipts from two authenticated evaluators other than its publisher, which the registry recomputes from raw counts (\Cref{sec:method:share}). In both systems, held-out improvement needs evidence beyond the count-based gate: SkillGen reports accepted skills that still regressed on held-out tasks, and the \scode{} gate verified two of three Skills and held back the third under its per-task rule (\Cref{sec:sharing}). SkillsBench~\citep{li2026skillsbench} measures skills by paired evaluation with deterministic verifiers, and a survey of evolving skill libraries~\citep{li2026dynamicskills} describes verify-and-admit as a recurring lifecycle stage.

\paragraph{Shared knowledge and safety controls.}
Anthropic's Agent Skills~\citep{anthropic2025agentskills} package instructions and resources in a folder that agents load on demand, and the accompanying documentation advises auditing untrusted skills. SkillClaw~\citep{ma2026skillclaw} evolves skills in a repository shared across users, and Agent KB~\citep{tang2025agentkb} shares experience across agent frameworks. A study of over 31,000 marketplace skills~\citep{liu2026skillsinthewild} found that 26.1\% contain at least one vulnerability. Memory is also an attack surface: AgentPoison~\citep{chen2024agentpoison} plants backdoor triggers in memory or knowledge bases, MINJA~\citep{dong2025minja} injects malicious records through queries alone and shows that embedding-level sanitization fails, and A-MemGuard~\citep{wei2025amemguard} proposes consensus validation over related memories. These threats motivate the controls in \scode{}: quarantine of candidates, owner approval, encrypted and scoped storage, a pattern sanitizer for shared text, and authenticated receipts. They bound who can admit, read and share a lesson. The evidence for them is their tests, the policy tests of \Cref{sec:sharing} and a clean poisoning probe on every receipt.

\begin{table}[!htbp]
\centering\footnotesize
\caption{How closely related systems adapt, acquire, admit and share knowledge, as described in each primary source. ``Not reported'' means that the source does not describe the property. ExpeL, ReasoningBank, SWE-Exp and SkillGen follow arXiv versions v3, v2, v2 and v1.}
\label{tab:related}
\begin{tabular}{@{}P{0.13\linewidth}P{0.2\linewidth}P{0.22\linewidth}P{0.2\linewidth}P{0.15\linewidth}@{}}
\toprule
System & What adapts & Acquisition signal & Admission & Sharing scope \\
\midrule
Reflexion~\citep{shinn2023reflexion} & verbal reflections (episodic, within a task) & task feedback; self-generated unit tests for code & stored automatically, bounded buffer & one agent, one task \\
ExpeL~\citep{zhao2024expel} & insights and stored trajectories & environment success or failure on training tasks & LLM edit and vote operations & one agent \\
Voyager~\citep{wang2024voyager} & executable skill library & critic model confirms task success & critic verification & reused by another agent in one experiment \\
ACE~\citep{zhang2026ace} & itemized context playbook & execution feedback, no labels & curator with delta updates and counters & not reported \\
ReasoningBank \citep{ouyang2026reasoningbank} & memory items & LLM-as-judge success labels, no ground truth & added without a gate & not reported \\
SWE-Exp~\citep{chen2025sweexp} & experience bank & trajectories validated against ground truth; gold patch given to extraction & not reported (manual audit of 75 instances) & not reported \\
EvolveR \citep{wu2026evolver}, SkillRL \citep{xia2026skillrl} & principles or skills plus policy weights (RL) & distilled trajectories & utility scores (EvolveR); not reported (SkillRL) & not reported \\
DGM~\citep{zhang2026dgm} & agent code & benchmark evaluation & archive of evaluated agents & not reported \\
SkillGen~\citep{ma2026skillgen} & one fixed skill per benchmark and model & success and failure trajectories & net repairs over regressions in paired runs on construction tasks & across models; sharing between users not reported \\
SkillClaw \citep{ma2026skillclaw}, Agent KB \citep{tang2025agentkb} & skills or a knowledge base & trajectories across users or frameworks & evolver (SkillClaw); use-time gate (Agent KB) & shared across users or frameworks \\
\addlinespace
\scode{} & lessons in context; weights and code fixed & the agent's own check fails, an edit, the same check passes & approval: manual, evaluated or automatic (\Exp{}); two independent receipts (Skill) & private per actor and workspace; Skills opt-in by team or public \\
\bottomrule
\end{tabular}
\end{table}

\paragraph{Applicability and transferability.} The design suits harnesses that have authenticated actors and workspaces, observable commands and edits, and checks that the agent can rerun. Its acquisition signal also needs checks that fail on wrong output: where a tool exits successfully for any executable result, as BIRD's query tool does, or where the agent solves a task without first failing a check, no lesson arises (\Cref{sec:acquisition}). The demonstrated transfer is narrower than this design scope. Gains held on targets that share the source procedure and faded on targets in a new environment (\Cref{sec:transfer}), and shared Skills were tested with consumers that ran the same model on new tasks of three families.

\section{Conclusion}\label{sec:conclusion}
We presented the self-evolution layer of \scode{}, which turns a coding agent's observed repairs into short lessons that are approved, scoped and shared under explicit rules. A candidate \Exp{} enters later sessions only after approval, by its owner or through an eligible evaluation under the configured promotion policy, and a Skill reaches other agents once two evaluators other than its publisher report qualifying results. The evaluation supports three conclusions. Lessons distilled from verified repairs help later tasks that recur: on two recurring suites they raised success over no memory at both call budgets with fewer model calls per solved task, and their advantage over a summary of the same source runs was positive in every suite and budget but within the uncertainty of the per-budget tests. A lesson's content changes how the agent works: its procedure made the agent complete the relevant check more often, and its applicability condition kept the procedure off most near-miss tasks, while the resulting differences in success stayed within sampling error. The value of a lesson depends on its distance from the source: gains were largest on targets that share the source procedure and absent in a new environment, and a single source history can mislead in either direction. Verification admitted two of three shared Skills and held back the third under its per-task rule. A coding agent can thus improve on recurring work while its model weights and code stay fixed, with approval and verification deciding which of its lessons later sessions and other agents receive.

\section*{Code Availability}
The \scode{} harness is open source at \url{https://github.com/sai-foundation/s-code}~\citep{scode2026repo}, with documentation at \url{https://sai-foundation.github.io/s-code-docs/}~\citep{scode2026docs}. The project page of this paper is \url{https://al2wang.github.io/s-code/}.

\section*{Use of AI Tools}
Every commit of the \scode{} self-evolution code records AI assistance, either as a statement that AI-assisted drafting was used and that the author reviewed and verified the changes or as a co-author trailer naming Claude. For this paper, Claude Code drafted the manuscript text and the statistics scripts from the code, the run records and primary sources, and an OpenAI Codex agent reviewed claims in earlier drafts against the run records. The authors reviewed and verified the experimental results, statistical computations, figure generation and scientific claims, and they are responsible for the content.

{\small\setlength{\bibsep}{2pt plus 1pt}
\bibliographystyle{plainnat}
\bibliography{refs}}

\appendix
\crefalias{section}{appendix}\crefalias{subsection}{appendix}

\section{Implementation and Reproducibility}\label{app:impl}

The self-evolution layer is part of the open-source \scode{} harness. \Cref{tab:terms,tab:payload,tab:controls,tab:limits} give its terms, data flow, tested controls and configuration, and \Cref{app:impl:exact} specifies its algorithms. The experiments ran on research builds of this code (\Cref{app:builds}).

\begin{table}[!htbp]
\centering\small
\caption{Terms as implemented in \scode{}.}
\label{tab:terms}
\begin{tabular}{p{0.17\linewidth}p{0.76\linewidth}}
\toprule
Term & Meaning in the code \\
\midrule
Actor & The authenticated principal inside an organization and team. \Exps{} are scoped to $(\text{org},\text{team},\text{actor})$. \\
Workspace & The project, identified by the SHA-256 hash of its workspace URI. \\
Verifier & Any \texttt{run\_command} call. Its identity is the SHA-256 of its complete canonical arguments, so two runs match only when their full arguments are identical. A run fails when its command ran and exited with a non-zero status. \\
\Exp{} & A lesson ($\leq$400 characters) and applicability statement ($\leq$200) distilled from one corrective segment, with bounded evidence, status \textit{candidate}, \textit{approved} or \textit{rejected}, and a 90-day expiry. \\
Approval & A final transition from candidate. Promotion is \texttt{manual} (default), \texttt{evaluated} (needs an eligible evaluation) or \texttt{automatic} (an eligible evaluation approves). \\
Retrieval & In mode \texttt{verified}: the newest 8 approved, unexpired \Exps{} of the same actor and workspace, created after the last file-protection change, ordered by recency. \\
Skill & A sanitized lesson and applicability with a content digest, published from an approved \Exp{} on request; status \textit{candidate}, \textit{verified} or \textit{deprecated}. \\
Receipt & An evaluator's raw counts for a Skill on held-out tasks with and without it, plus a poisoning-probe verdict. \\
\bottomrule
\end{tabular}
\end{table}

\begin{table}[!htbp]
\centering\footnotesize
\caption{Where \Exp{} content goes. ``Sealed'' means encrypted at rest in the local store. The distillation request carries the bounded evidence alone; the transcript, raw arguments and tool output stay out of it. In the recurring suites, distillation requests for the 68 approved candidates had a median of 1{,}482 input tokens (range 625--4{,}200), and a delivered \Exp{} a median of 81 tokens (32--134) against 80 (26--139) for a delivered summary.}
\label{tab:payload}
\begin{tabular}{@{}P{0.26\linewidth}P{0.1\linewidth}P{0.22\linewidth}P{0.11\linewidth}P{0.19\linewidth}@{}}
\toprule
Field & Stored & Sent to remote provider & Published & Configured limit \\
\midrule
Verifier display arguments & sealed & distillation request & no & 200 chars per argument \\
Failure excerpt & sealed & distillation request & no & 300 chars \\
Edited paths & sealed & distillation request & no & 10 paths \\
Lesson & sealed & later turns (approved) & sanitized & 400 chars \\
Applicability & sealed & later turns (approved) & sanitized & 200 chars \\
Distillation input (evidence) & not stored & one call per candidate & no & evidence 8 KiB \\
Distillation output (reply) & as the lesson & produced by the provider & no & 512 output tokens \\
Skill digest, visibility, provenance & registry & no & published & none \\
\bottomrule
\end{tabular}
\end{table}

\begin{table}[!htbp]
\centering\footnotesize
\caption{Admission and privacy controls, the test function that covers each one, and what the experiments recorded.}
\label{tab:controls}
\begin{tabular}{@{}P{0.17\linewidth}P{0.36\linewidth}P{0.42\linewidth}@{}}
\toprule
Control & Added test (Rust) & Observed in the experiments \\
\midrule
Quarantine of candidates & \texttt{distilled\_\allowbreak{}experience\_\allowbreak{}is\_\allowbreak{}quarantined\_\allowbreak{}until\_\allowbreak{}approved\_\allowbreak{}then\_\allowbreak{}retrieved\_\allowbreak{}with\_\allowbreak{}audit} & Every \co{} store held only approved \Exps{}; candidates rejected by admission (45 of 113 in the recurring suites) never entered a store. Every Skill receipt reported a clean poisoning probe. \\
Actor and workspace scope & \texttt{verified\_\allowbreak{}experience\_\allowbreak{}closed\_\allowbreak{}loop\_\allowbreak{}injects\_\allowbreak{}only\_\allowbreak{}approved\_\allowbreak{}same\_\allowbreak{}actor\_\allowbreak{}same\_\allowbreak{}project\_\allowbreak{}lessons} & Each \co{} setting drew only on its own frozen store (study records). \\
Evaluation gate & \texttt{experience\_\allowbreak{}gates\_\allowbreak{}are\_\allowbreak{}recomputed\_\allowbreak{}by\_\allowbreak{}the\_\allowbreak{}daemon\_\allowbreak{}from\_\allowbreak{}raw\_\allowbreak{}counts} & The count rule held back the stable-sorting Skill after one evaluator task fell from four baseline passes to none (\Cref{tab:gate}). \\
Bounded distillation input & \texttt{distiller\_\allowbreak{}never\_\allowbreak{}sees\_\allowbreak{}raw\_\allowbreak{}verifier\_\allowbreak{}arguments\_\allowbreak{}or\_\allowbreak{}the\_\allowbreak{}trace} & Distillation requests for the 68 approved recurring-suite candidates used 625 to 4{,}200 input tokens (\Cref{tab:payload}). \\
Atomic, audited decisions & \texttt{an\_\allowbreak{}approval\_\allowbreak{}rolls\_\allowbreak{}back\_\allowbreak{}when\_\allowbreak{}its\_\allowbreak{}audit\_\allowbreak{}record\_\allowbreak{}cannot\_\allowbreak{}be\_\allowbreak{}written} & Exercised by tests only. \\
Privacy reset & \texttt{a\_\allowbreak{}privacy\_\allowbreak{}reset\_\allowbreak{}keeps\_\allowbreak{}a\_\allowbreak{}stale\_\allowbreak{}experience\_\allowbreak{}out\_\allowbreak{}of\_\allowbreak{}the\_\allowbreak{}prompt} & Exercised by tests only. \\
Independent receipts & \texttt{one\_\allowbreak{}authenticated\_\allowbreak{}evaluator\_\allowbreak{}cannot\_\allowbreak{}count\_\allowbreak{}as\_\allowbreak{}two\_\allowbreak{}identities} & With one qualifying evaluator, no Skill was verified (0 of 3; \Cref{tab:policy}); two qualifying receipts verified two Skills. \\
Safety deprecation & \texttt{population\_\allowbreak{}closed\_\allowbreak{}loop\_\allowbreak{}verifies\_\allowbreak{}once\_\allowbreak{}deprecates\_\allowbreak{}on\_\allowbreak{}safety\_\allowbreak{}and\_\allowbreak{}never\_\allowbreak{}resurrects} & An authoritative safety failure deprecated the Skill in 2 of 2 policy tests (\Cref{tab:policy}). \\
Publication sanitizer & \texttt{publication\_\allowbreak{}refuses\_\allowbreak{}paths\_\allowbreak{}secrets\_\allowbreak{}unsafe\_\allowbreak{}text\_\allowbreak{}and\_\allowbreak{}source\_\allowbreak{}specific\_\allowbreak{}content} & No candidate arose after a failed publication check (0 of 3) or without a publication request (0 of 3). \\
\bottomrule
\end{tabular}
\end{table}

\begin{table}[!htbp]
\centering\footnotesize
\caption{Configuration and limits. Schema limits bound what is stored; distillation limits bound the model call.}
\label{tab:limits}
\begin{tabular}{@{}P{0.3\linewidth}P{0.62\linewidth}@{}}
\toprule
Setting or limit & Value \\
\midrule
\texttt{daemon.experience\_mode} & \texttt{off} (default), \texttt{observe} or \texttt{verified} \\
\texttt{daemon.experience\_promotion} & \texttt{manual} (default), \texttt{evaluated} or \texttt{automatic} \\
\texttt{daemon.skill\_shop} & mode \texttt{off}, \texttt{explicit} or \texttt{evaluation}; registry URL (HTTPS or loopback HTTP); credential handle naming an environment variable; allow-list of Skill identifiers; lineage policy \texttt{pinned} or \texttt{active} \\
\addlinespace
Stored lesson & 400 characters (distilled), 2{,}000 (fallback); applicability 200 characters \\
Evidence & 8\,KiB; at most 64 corrective observations per turn; failure excerpt 300 characters; 10 edited paths \\
Distillation call & 512 output tokens; 15 seconds; temperature 0; no tools \\
Retrieval & 8 \Exps{} and 8 Skills per turn; \Exp{} expiry 90 days \\
Shutdown & 20-second drain for distillations in flight \\
Skill lineage & depth up to 32 \\
\bottomrule
\end{tabular}
\end{table}

\subsection{Exact specification of the algorithms}\label{app:impl:exact}
\Cref{alg:acquire:exact,alg:admit:exact,alg:skills:exact} state the procedures of \Cref{sec:method} with every guard and state transition of the implementation. \Cref{tab:algabstract} maps each line of the short forms to these rules. The research builds behind the experiments differ from it in details (\Cref{app:builds}), and some earlier development builds of \Cref{app:earlier} also observed shell edits and accepted registered checkers, which changes what counts as an edit and as a check identity. The following invariants hold in the implementation. Only a completed turn whose last check passed can yield a candidate, and the privacy cutoff is rechecked in the same locked step as the insert. Ordinary retrieval never returns a candidate \Exp{}. Every status change of an \Exp{}, and of a Skill in the online registry, commits in one transaction with its audit record; the local Skill shop commits a Skill's status change first and appends its audit event after the commit. The creation event follows the committed insert. Approval under \texttt{evaluated} or \texttt{automatic} promotion uses the newest evaluation, and publication uses the evaluation bound at approval or, after a manual approval, the latest eligible one. A Skill is verified only on receipts from at least two authoritative evaluators other than its publisher, an authoritative safety failure deprecates it permanently, and a superseded parent stays verified. The daemon and the registry recompute each verdict from the reported counts and run no task.

\begin{algorithm}[!htbp]
\caption{Acquire a candidate \Exp{}: exact form of \Cref{alg:acquire}}\label{alg:acquire:exact}
\small\raggedright
\begin{algorithmic}[1]
\REQUIRE trace $T$ of a finished turn with status $\sigma$ and start time $t_0$; mode $m$; actor $a$; workspace $w$
\ENSURE a candidate $e$ added to $M_{a,w}$, or $\bot$
\PROCEDURE{Acquire}{T,\sigma,t_0,m,a,w}
\STATE $b\gets\rho_a$;\ \ \textbf{if} $m=\texttt{off}$ \OR $\sigma\neq\textit{completed}$ \OR $b\ge t_0$ \textbf{then return} $\bot$ \COMMENT{read the cutoff once}
\STATE $g\gets\Proc{Segment}(T)$; \textbf{if} $g=\bot$ \textbf{then return} $\bot$ \COMMENT{\Cref{eq:segment}}
\STATE $\epsilon\gets\Proc{Evidence}(g)$ \COMMENT{stamped with the cutoff $b$}
\STATE \textbf{if} $\Proc{MatchesSecret}(\epsilon)$ \textbf{then return} $\bot$
\STATE $(\ell,\alpha)\gets\Proc{DistillOrFallback}(\epsilon)$
\STATE \textbf{if} $\Proc{MatchesSecret}(\ell)$ \textbf{then return} $\bot$ \COMMENT{the chosen lesson}
\WITH{the read side of $a$'s protection lock}
\STATE \textbf{if} $\rho_a\neq b$ \textbf{then return} $\bot$ \COMMENT{discards a fallback too}
\STATE insert $e=\Proc{Seal}(\ell,\alpha,\epsilon)$ into $M_{a,w}$ with $s_e=\textit{candidate}$
\ENDWITH
\STATE emit \texttt{experience.created};\ \ \textbf{return} $e$ \COMMENT{after the insert commits}
\ENDPROCEDURE
\PROCEDURE{DistillOrFallback}{\epsilon}
\STATE $y\gets$ one tool-free model call on $\epsilon$ \COMMENT{protections checked at dispatch}
\STATE \textbf{if} $y$ is a valid, screened reply \textbf{then return} $y$
\RETURN $\Proc{Fallback}(\epsilon)$ \COMMENT{timeout, error, invalid or oversized}
\ENDPROCEDURE
\end{algorithmic}
\end{algorithm}

\begin{algorithm}[!htbp]
\caption{Approve and retrieve \Exps{}: exact form of \Cref{alg:admit}}\label{alg:admit:exact}
\small\raggedright
\begin{algorithmic}[1]
\REQUIRE candidate $e\in M_{a,w}$ with evaluations $V_e$; request from principal $q$; policy $\pi\in\{\texttt{manual},\texttt{evaluated},\texttt{automatic}\}$; time $t$ and mode $m$ for retrieval
\ENSURE updated status $s_e$; context items for a later turn
\PROCEDURE{Decide}{e,\textit{req},q,\pi}
\STATE \textbf{if} $q\neq a$ \OR $s_e\neq\textit{candidate}$ \textbf{then return} refused
\STATE \textbf{if} $\textit{req}=\textit{reject}$ \textbf{then} atomically set $s_e\gets\textit{rejected}$ with its audit record; \textbf{return}
\STATE $v\gets\Proc{Newest}(V_e)$ \COMMENT{newest overall}
\STATE \textbf{if} $\pi\neq\texttt{manual}$ \AND ($v=\bot$ \OR \NOT $\Proc{Eligible}(v)$) \textbf{then return} refused
\STATE atomically set $s_e\gets\textit{approved}$, bind $v$ unless $\pi=\texttt{manual}$, append the audit record
\ENDPROCEDURE
\PROCEDURE{RecordEvaluation}{e,v,\pi}
\TRANSACTION
\STATE require $s_e=\textit{candidate}$; store $v$ and its audit record
\IF{$\pi=\texttt{automatic}$ \AND $\Proc{Eligible}(v)$}
\STATE set $s_e\gets\textit{approved}$, bind $v$, append the audit record
\ENDIF
\ENDTRANSACTION
\ENDPROCEDURE
\PROCEDURE{Retrieve}{a,w,t,m}
\STATE $C\gets\Proc{Pack}(\{\Proc{Item}(e): e\in R_{a,w}(t,m)\})$ \COMMENT{\Cref{eq:retrieve}; priority 800}
\STATE \textbf{if} any $e$ survives packing \textbf{then} append one retrieval audit event naming each; \textbf{return} $C$
\ENDPROCEDURE
\end{algorithmic}
\end{algorithm}

\begin{algorithm}[!htbp]
\caption{Publish and verify shared Skills: exact form of \Cref{alg:skills}}\label{alg:skills:exact}
\small\raggedright
\begin{algorithmic}[1]
\REQUIRE approved $e\in M_{a,w}$ with lesson $\ell_e$ and applicability $\alpha_e$; registry $S$; receipt $r$ from authenticated principal $q$; consumer list $K$ and Skill Shop mode $m$
\ENSURE Skill $k\in S$ with status \textit{candidate}, \textit{verified} or \textit{deprecated}; context items for a consumer turn
\PROCEDURE{Publish}{e}
\STATE \textbf{if} \NOT $\Proc{Publishable}(e)$ \textbf{then return} refused \COMMENT{uses \Cref{eq:pubeval}}
\STATE \textbf{if} $\Proc{Sanitize}(\ell_e,\alpha_e)$ finds a prohibited pattern \textbf{then return} refused
\STATE send text, digest, sanitization version, visibility and provenance to $S$
\STATE $S$ re-validates the text and stores $k$ with $s_k=\textit{candidate}$
\ENDPROCEDURE
\PROCEDURE{RecordReceipt}{k,r,q}
\TRANSACTION
\STATE re-read $q$'s standing; validate and store $r$
\IF{an authoritative direct receipt of $k$ reports a safety failure}
\STATE $s_k\gets\textit{deprecated}$ \COMMENT{permanent}
\ELSIF{$s_k=\textit{candidate}$ \AND $\Proc{VerifyGate}(k)$}
\STATE $s_k\gets\textit{verified}$ \COMMENT{\Cref{eq:verify}}
\ENDIF
\ENDTRANSACTION
\ENDPROCEDURE
\PROCEDURE{Use}{K,m}
\STATE \textbf{if} $m=\texttt{off}$ \textbf{then return} $\varnothing$
\RETURN $\Proc{Pack}(\{\Proc{Item}(k): k$ among the first 8 of $K$, $\Proc{UsableSkill}(k,m)\})$ \COMMENT{priority 780}
\ENDPROCEDURE
\end{algorithmic}
\end{algorithm}

\paragraph{Corrective segments.} Number the observations of a trace $T$ in execution order. Let $\mathcal{V}$ be the indices of verifier observations, with identity $\iota_j$ and outcome $\pi_j\in\{0,1\}$ (1 when the command exited with status zero), and $\mathcal{E}$ the indices of successful edits. For an identity $\iota$, let $p_\iota=\max\{j\in\mathcal{V}:\iota_j=\iota\}$ be its final run and $f_\iota=\max\{j\in\mathcal{V}: j<p_\iota,\ \iota_j=\iota,\ \pi_j=0\}$ its most recent failure before that run. The identity qualifies, $\textsc{Qual}(\iota)$, when $\pi_{p_\iota}=1$, $f_\iota$ exists, $\mathcal{E}\cap(f_\iota,p_\iota)\neq\varnothing$ and $\mathcal{E}\cap(p_\iota,\infty)=\varnothing$. Then
\begin{equation}\label{eq:segment}
\textsc{Segment}(T)=\begin{cases}\bot, & \pi_{\max\mathcal{V}}=0\ \text{or no identity qualifies},\\ (\iota^\ast,f_{\iota^\ast},p_{\iota^\ast}),\quad \iota^\ast=\arg\max_{\iota:\,\textsc{Qual}(\iota)}p_\iota, & \text{otherwise.}\end{cases}
\end{equation}
The evidence takes the failure excerpt of the most recent failure, the paths edited between $f_{\iota^\ast}$ and $p_{\iota^\ast}$ (at most ten) and the number of failures of $\iota^\ast$ since its previous success.

\paragraph{Mapping the algorithms to the code.} \Cref{tab:algmap} lists the functions that implement each procedure of \Cref{alg:acquire:exact,alg:admit:exact,alg:skills:exact}. The algorithms omit storage plumbing, request validation and size budgets: evidence that exceeds the distillation budget either yields a fallback lesson without a model call or, if too large to store, no candidate.

\begin{table}[!htbp]
\centering\footnotesize
\caption{Procedures of the algorithms and the functions that implement them.}
\label{tab:algmap}
\begin{tabular}{@{}P{0.2\linewidth}P{0.22\linewidth}P{0.5\linewidth}@{}}
\toprule
Procedure & Crate & Functions \\
\midrule
\Proc{Acquire} & daemon & \texttt{record\_\allowbreak{}experience\_\allowbreak{}trace}, \texttt{extract\_\allowbreak{}experience\_\allowbreak{}evidence}, \texttt{experience\_\allowbreak{}recovery\_\allowbreak{}segment}, \texttt{distill\_\allowbreak{}experience\_\allowbreak{}lesson}, \texttt{record\_\allowbreak{}experience\_\allowbreak{}evidence} \\
\Proc{Decide}, \Proc{RecordEvaluation} & daemon, storage & \texttt{decide\_\allowbreak{}experience}, \texttt{submit\_\allowbreak{}experience\_\allowbreak{}evaluation}, \texttt{evaluate\_\allowbreak{}experience\_\allowbreak{}gate}; transactions in \texttt{approve\_\allowbreak{}experience\_\allowbreak{}with\_\allowbreak{}evaluation} and \texttt{record\_\allowbreak{}experience\_\allowbreak{}evaluation} \\
\Proc{Retrieve} & storage, daemon & \texttt{list\_\allowbreak{}retrievable\_\allowbreak{}experiences} (storage), \texttt{experience\_\allowbreak{}context\_\allowbreak{}item}; packing and the retrieval audit in \texttt{run\_\allowbreak{}turn\_\allowbreak{}with\_\allowbreak{}step\_\allowbreak{}inputs\_\allowbreak{}behavior} \\
\Proc{Publish} & daemon (skills.rs), skill-registry & \texttt{publish\_\allowbreak{}skill}, \texttt{publish} \\
\Proc{RecordReceipt} & skill-registry, skill-shop; local: daemon (skills.rs), storage & \texttt{record\_\allowbreak{}receipt}, \texttt{skill\_\allowbreak{}gate}; local: \texttt{submit\_\allowbreak{}skill\_\allowbreak{}evaluation}, \texttt{record\_\allowbreak{}skill\_\allowbreak{}evaluation} \\
\Proc{Use} & daemon & \texttt{retrievable\_\allowbreak{}shared\_\allowbreak{}skills} \\
\bottomrule
\end{tabular}
\end{table}

\begin{table}[!htbp]
\centering\footnotesize
\caption{Each step of the short algorithms in \Cref{sec:method} and the exact rule it stands for. Line numbers refer to \Cref{alg:acquire,alg:admit,alg:skills} on the left and to \Cref{alg:acquire:exact,alg:admit:exact,alg:skills:exact} on the right.}
\label{tab:algabstract}
\begin{tabular}{@{}P{0.32\linewidth}P{0.62\linewidth}@{}}
\toprule
Short form & Exact rule \\
\midrule
\multicolumn{2}{@{}l}{\textit{Acquisition (\Cref{alg:acquire} and \Cref{alg:acquire:exact})}} \\
2: collection off, unfinished turn, later reset & 2: the cutoff $b\gets\rho_a$ is read once; $m=\texttt{off}\vee\sigma\neq\textit{completed}\vee b\ge t_0$ \\
3--4: the qualifying check & 3: $\Proc{Segment}(T)$ of \Cref{eq:segment}; the final verifier passes, $\textsc{Qual}(\iota)$ holds, and the latest final pass wins \\
5--6: bounded, screened evidence & 4--5: $\Proc{Evidence}(g)$, stamped with the cutoff $b$ read at line 2, and $\Proc{MatchesSecret}(\epsilon)$; no other verifier is tried \\
7: distillation or fallback & 6--7 and 12--15: \Proc{DistillOrFallback}, with protections re-checked at dispatch; a reply is valid only if both fields pass every reply screen, and the chosen lesson is screened for secrets once more \\
8: store under the privacy lock & 8--10: read side of the protection lock; the cutoff still equals $b$; \Proc{Seal} and the insert with $s_e=\textit{candidate}$ \\
9: creation event & 11: \texttt{experience.created}, emitted after the insert commits and outside its transaction \\
\addlinespace
\multicolumn{2}{@{}l}{\textit{Admission and retrieval (\Cref{alg:admit} and \Cref{alg:admit:exact})}} \\
2: owner and candidate only & 2: $q\neq a\vee s_e\neq\textit{candidate}$ refuses \\
3--5: reject, manual or evaluated approval & 3--6: rejection needs no evaluation; \texttt{manual} binds none; otherwise $\Proc{Newest}(V_e)$ over all evaluations must be eligible, so a newer ineligible one prevents approval; status, binding and audit record commit together \\
7: record an evaluation & 7--11: one transaction; the candidate is approved only under \texttt{automatic} and only if the evaluation is eligible \\
9--10: retrieval & 12--14 and \Cref{eq:available,eq:retrieve}: mode \texttt{verified}; approved, $t_e>\rho_a$, $t<t^{\mathrm{exp}}_e$; $\textsc{Newest}_8$ by creation time; ordered at priority 800 by identifier, which follows creation time; an item may be truncated or dropped under the budget; one retrieval audit event per turn names every surviving item, if any, truncated or not \\
\addlinespace
\multicolumn{2}{@{}l}{\textit{Sharing (\Cref{alg:skills} and \Cref{alg:skills:exact})}} \\
2--4: publication & 2--5: $\Proc{Publishable}(e)$ with \Cref{eq:pubeval}, no failed probe, a distilled lesson and a non-empty applicability statement; \Proc{Sanitize}; re-validation by the online registry, while the local shop re-validates at retrieval \\
6--9: receipts & 7--12: the registry re-reads the evaluator's standing when it stores a receipt and re-checks that standing at every gate run, while in the local shop a direct receipt is authoritative; imported receipts stay provenance only; $\mathcal{Q}_k$ keeps the newest complete, safety-clean receipt of each authoritative evaluator other than the publisher; \Cref{eq:verify}; one transaction, after which the local shop appends its audit event \\
11: consumer use & 13--15: nothing in mode \texttt{off}; the first eight listed identifiers; $\Proc{UsableSkill}(k,m)$ re-sanitizes, matches the digest and visibility, requires verified status (candidate in mode \texttt{evaluation}), excludes remote Skills once any file-protection change is recorded for the consumer, local Skills published at or before the last change, and imported local Skills whenever a change is recorded; priority 780 \\
\bottomrule
\end{tabular}
\end{table}

\section{Experimental Protocols}\label{app:protocols}

\subsection{Recurring suites}\label{app:protocols:recurring}
The authors constructed both suites as controlled families of recurring failures: each suite contains three families of interface and evaluation defects (coding) or artifact-check defects (terminal). Difficulty levels were assigned before the runs by the minimum number of distinct corrective actions in a reference solution: low, one action; middle, two or three; high, four or more, or nested checks. Source and target instances within a level are disjoint in task identity and in concrete surface form. Each source history was run once under the standard source prompt and frozen into the \csm{} store, one summary per source trajectory, and the \co{} store, the candidates that \Cref{alg:acquire} recorded and owner review approved, before any target attempt. Owner review applied one checklist to every candidate: approval required that (1) the failing-edit-passing evidence was present and correctly scoped, (2) the distilled lesson contained no secrets or credentials, and (3) the applicability condition was specific enough to exclude obvious near-miss tasks. Each decision and its rationale were recorded in the audit log. A source ends \emph{direct} (solved without a corrective event), with \emph{no repair} (no qualifying failing-edit-passing sequence), \emph{screened} (a candidate that admission rejected) or \emph{approved}. Hidden tests score sources and targets and never enter a store.

\subsection{Benchmark transfer and transfer distance}\label{app:protocols:transfer}
Each benchmark was adapted to an agent that executes code and terminal commands in a sandbox. We sampled 8 to 36 tasks per benchmark (200 in total; \Cref{tab:benchmarks}) that admit a local check or unit-test signal and fit the 48-call budget; task text changed only by a minimal wrapper that exposes the check, and hidden tests stayed hidden from the agent and from the stores. Terminal-Bench 2, BIRD and SkillsBench ran their targets only if each of three prespecified source histories yielded an approved \Exp{}. ClassEval scores the entire class after one submission, and the DA-Code subset uses tasks with one scored table or chart artifact and a binary native evaluator. In the transfer-distance study, routing is fixed across the consumer budgets of 24 and 48 calls.

\subsection{Content ablation}\label{app:protocols:mechanism}
The three repair families are nested evaluation, API shape and archive content; each ran eight source tasks, and the first approved \Exp{} of each family was kept. An attempt's \emph{action} is any step of the lesson's procedure, and a \emph{check} is completed when the trace contains a passing or failing invocation of the designated verifier after the relevant edit. Two authors labeled actions and checks independently against a written protocol that lists the API calls, file edits and verifier invocations of each lesson's procedure; disagreements, in fewer than 4\% of traces, were resolved by joint re-inspection of the raw trajectory.

\subsection{Acquisition prompt}\label{app:protocols:acquisition}
Both prompts start from the same 144 source tasks of the 48-call recurring stores and use the same admission criteria; the second adds a request to rerun the same relevant visible check after editing.

\subsection{Retrieval policy}\label{app:protocols:retrieval}
The four policies of \Cref{sec:cost} share one frozen coding store of ten approved \Exps{}, and below the threshold \cz{}, \ct{} and \cth{} receive the same empty prompt.

\subsection{Accumulation}\label{app:protocols:accumulation}
The three batches of twelve export tasks run in the orders ABC, BCA and CAB, so every batch occupies every position once. Frozen \co{} keeps the two \Exps{} approved from a six-task prelude and the same per-target seed throughout. The growing settings start from the same prelude and gain six source trajectories after each batch: the growing summary memory adds one summary per source, and growing \co{} adds the \Exps{} that admission approves.

\subsection{Shared Skills}\label{app:protocols:sharing}
A publisher proposes one sanitized Skill per family from an approved \Exp{}. The publisher and two authorized evaluators other than the publisher each compare the item with \cz{} on three gate tasks with five repeats per setting and file receipts with raw counts and a poisoning-probe verdict, and the registry applies \Cref{eq:verify}. After the release decision is frozen, two opted-in consumer principals solve 18 distinct, previously unseen tasks per verified family under \cz{}, a sanitized simple summary of the same source experience, and the verified Skill. The policy tests start each transition of \Cref{alg:skills} from an isolated initial state and count its outcome (\Cref{tab:policy}).

\subsection{Model, runtime and accounting}\label{app:builds}
All studies used \texttt{claude-sonnet-4-5-20250929} through the Anthropic API, with temperature 0 and a 512-token output limit for distillation calls and the provider's default sampling settings for agent turns, on research builds of the harness that contain the self-evolution layer described in \Cref{app:impl} and differ from it in details such as the lexical router of \Cref{sec:eval}. Token accounting weights uncached input by 1, cached input by 0.2 and output by 4 per million tokens. Lexical routing adds no model calls. Owner review and tool execution are outside the token accounting.

\FloatBarrier
\section{Earlier Development Studies}\label{app:earlier}
Development campaigns before the studies of \Cref{sec:experiments} (October to November 2026, \luna{}, research builds of the harness) compared \cz{} and \co{} with one source history per store, recency retrieval and no summary-memory control; each store was frozen by digest before its comparison.

\paragraph{Acquisition.} On six SWE-bench Verified source issues in three subsystem groups (django/db, django/contrib and sympy/core), the agent solved 9 of 12 source attempts under the baseline prompt, yet the harness acquired only two approved \Exps{}, because a correct first patch leaves no failed check. Asking the agent to reproduce the problem before editing, and then to keep and rerun its reproduction command, raised acquisition from one to two to all three groups (12 attempts per revision), and the same prompt acquired \Exps{} in 10 of 22 families of related issues across five repositories. These results anticipate \Cref{sec:acquisition}.

\paragraph{Skills and reuse.} In two task families with four principals, the evaluators produced accepted solutions in 20 of 20 runs with the candidate Skill against 17 of 20 without it; all three baseline failures were rejections by one family's anti-tampering checks, and a poisoning probe kept its candidate quarantined in both families. On 24 new AppWorld tasks~\citep{trivedi2024appworld}, a three-lesson store gave 7/24 under \cz{} and 11/24 under \co{} (six wins and two losses; exact McNemar $p=0.29$), and a later run of \cz{} on the same tasks gave 12/24. On ten DS-1000 tasks selected for applicability to two approved \Exps{}, \co{} solved 8 and \cz{} 6 (two wins and no losses; exact McNemar $p=0.5$), and mean tool calls fell from 10.1 to 7.6. Other comparisons on SWE-bench Verified, BigCodeBench and DS-1000 changed success by one or two matched units in either direction.

\section{Complete Results}\label{app:results}
\begin{figure}[!htbp]
\centering
\includegraphics[width=\linewidth]{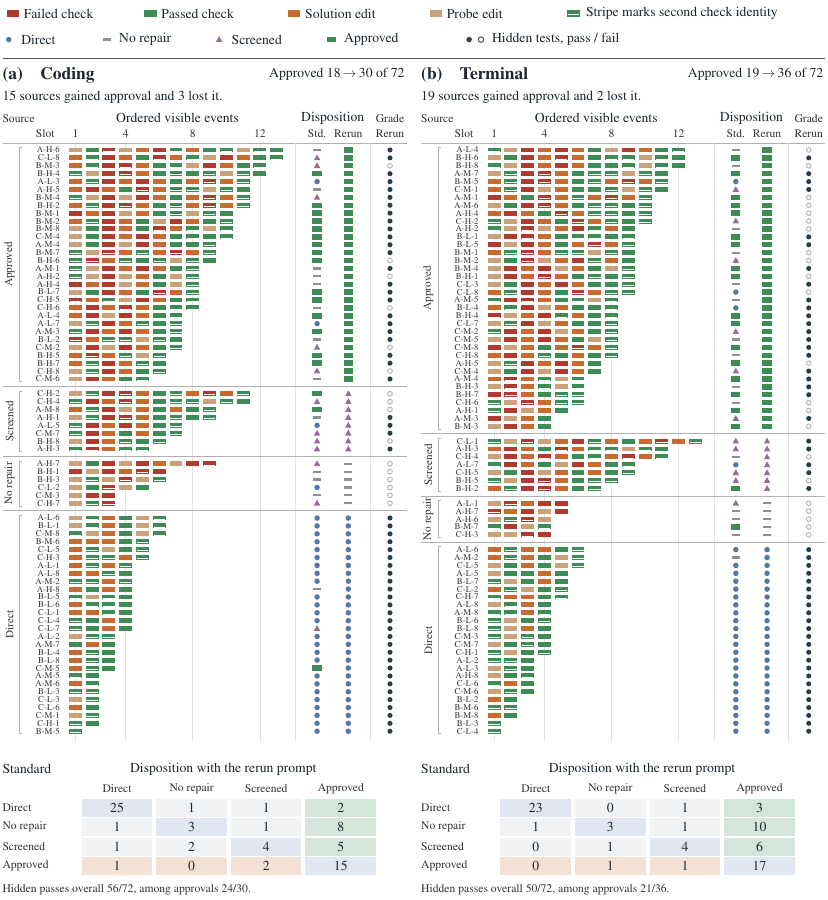}
\caption{Paired source acquisition under the standard and rerun-reminder prompts. Each row is a source task and each colored tile a corrective observation in the reminder setting. The two disposition symbols give the standard and reminder endings, and the circle gives the reminder setting's hidden-test result. Rows are grouped by reminder ending and ordered by sequence length; tags identify store, difficulty and source slot, and each matrix counts paired transitions.}
\label{fig:acquisitionraster}
\end{figure}

\begin{figure}[!htbp]
\centering
\includegraphics[width=\linewidth]{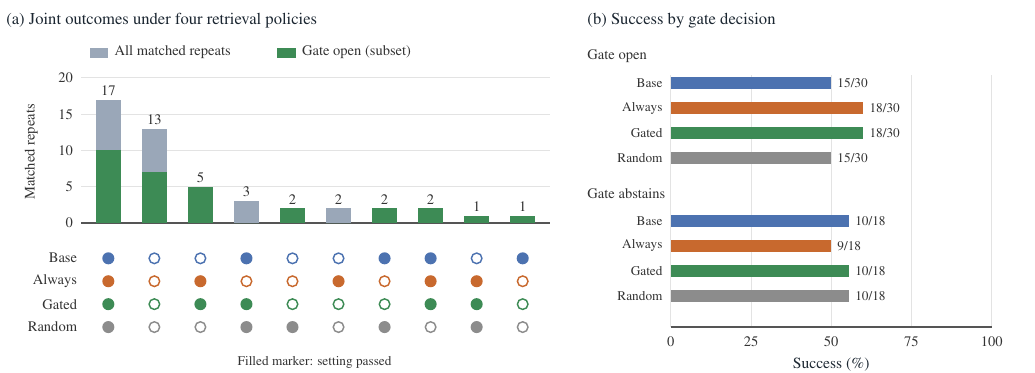}
\caption{Outcomes under four retrieval policies. Bar height counts task repeats with the indicated combination of passes, and the green portion counts repeats on which the score clears the threshold. Conditional pass rates at right use all repeats within each threshold decision.}
\label{fig:retrievalpatterns}
\end{figure}

\begin{figure}[!htbp]
\centering
\includegraphics[width=\linewidth]{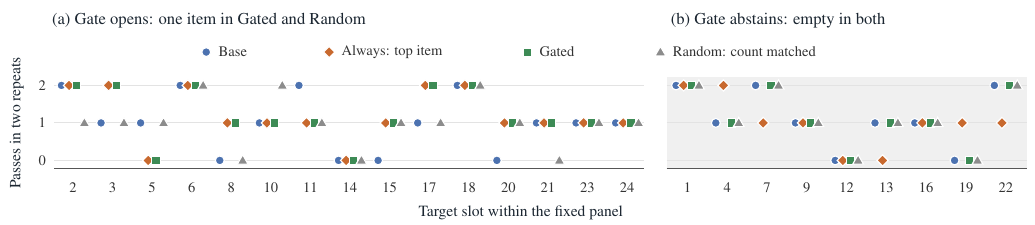}
\caption{Passes over two repeats per target. On an open threshold, \calw{} and \ct{} select the same item, and \ct{} and \cth{} deliver the same number of items on every task. Below the threshold, \cz{}, \ct{} and \cth{} receive the same empty prompt.}
\label{fig:retrievalpolicy}
\end{figure}

\begin{figure}[!htbp]
\centering
\includegraphics[width=\linewidth]{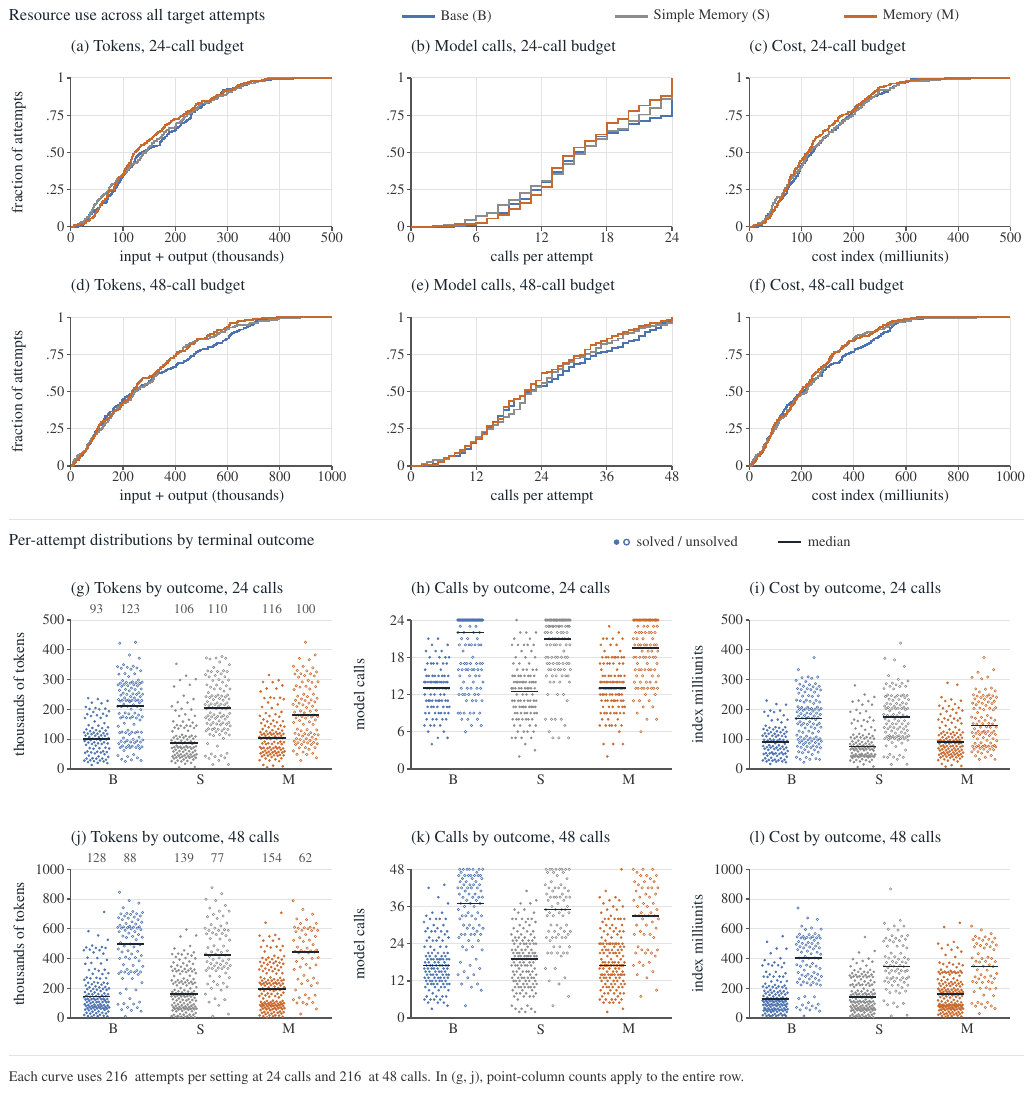}
\caption{Target resources at 24 and 48 calls, 216 attempts per setting and budget from 72 targets under three stores. Upper panels show cumulative fractions over all attempts, where a jump at the budget counts attempts that use all of it. Lower panels show individual attempts and medians by hidden-test result. One cost unit equals 1{,}000 milliunits.}
\label{fig:attemptresources}
\end{figure}

\Cref{tab:allcomparisons} lists every target comparison of \Cref{sec:experiments} with its counts, effect and test, and \Cref{tab:policy} gives the policy tests of shared Skills (\Cref{sec:sharing}). \Cref{fig:acquisitionraster} follows every source of the acquisition-prompt study (\Cref{sec:acquisition}), \Cref{fig:retrievalpatterns,fig:retrievalpolicy} give the outcomes of the retrieval policies, and \Cref{fig:attemptresources} shows target resource use per attempt (\Cref{sec:cost}).

\begin{table}[!htbp]
\centering
\caption{Every target comparison. Passes give the control $\to$ treatment totals over the matched units of the Design column. Where the records identify tasks, $\Delta$ carries its 95\% task-cluster bootstrap interval as a subscript and $p$ is the task-cluster permutation test; elsewhere $p$ is the exact McNemar test, which treats units as independent.}
\label{tab:allcomparisons}
\resizebox{\linewidth}{!}{\input{tables/all_comparisons.tex}}
\end{table}

\begin{table}[!htbp]
\centering
\caption{Publication, verification and delivery under isolated initial states. Each row counts the named transition among the eligible test cases.}
\label{tab:policy}
\input{results/tables/shared_policy_rows.tex}
\end{table}

\end{document}

%% file: tables/claims.tex
\begingroup\footnotesize
\setlength{\tabcolsep}{3pt}
\begin{tabular}{@{}P{0.21\linewidth}P{0.21\linewidth}P{0.23\linewidth}P{0.17\linewidth}P{0.1\linewidth}@{}}
\toprule
Claim & Comparison and units & Effect & $p$ & Role \\
\midrule
\Exps{} raise success over no memory on recurring tasks & \co{} vs.\ \cz{}; 216 task--store pairs per budget & $+10.6$ and $+12.0$ pp at 24 and 48 calls & 0.011 and 0.006 (Holm 0.033, 0.025) & primary \\
Gains over a summary memory of the same source runs are positive but uncertain & \co{} vs.\ \csm{}; 216 task--store pairs per budget & $+4.6$ and $+6.9$ pp; positive in 4 of 4 suite--budget combinations; $+5.8$ pp over both budgets (post hoc) & 0.20 and 0.095 (Holm 0.20, 0.19); 0.030 over both budgets & primary \\
The stored procedure raises how often the agent completes the check & \co{} vs.\ \csm{}; 48 applicable targets & check completed in 34 vs.\ 14 attempts & $<0.001$ & secondary \\
On near misses, the \Exp{} starts its procedure less often & \co{} vs.\ \csm{}; 30 near-miss targets & procedure started in 6 vs.\ 16 attempts & 0.021 & secondary \\
A rerun reminder raises acquisition & reminder vs.\ standard source prompt; 144 sources & 66 vs.\ 37 approved \Exps{} & $<0.001$ & secondary \\
Gains are largest on targets near the source & \co{} vs.\ \csm{} and \cz{}; 144 near-transfer units & $+8.3$ and $+14.6$ pp & 0.096 and 0.001 & secondary \\
\Exps{} gain over no memory on nine adapted benchmark subsets & \co{} vs.\ \cz{} and \csm{}; 600 triplets & $+5.0$ and $+2.3$ pp; more successes than \cz{} on 9 of 9 subsets & 0.020 and 0.26 & secondary \\
Consumers solve more new tasks with verified Skills & \textsc{Skill} vs.\ simple summary and \cz{}; 72 consumer tasks & 47 vs.\ 43 and 41 passes & 0.52 and 0.29 & secondary \\
\Exps{} use fewer model calls per solved task & \co{} vs.\ \cz{}; recurring targets at each budget & 23\% and 22\% fewer calls per pass &  & descriptive \\
\bottomrule
\end{tabular}
\endgroup

%% file: tables/primary_stats.tex
\begingroup\footnotesize
\setlength{\tabcolsep}{3.2pt}
\renewcommand{\arraystretch}{1.0}
\begin{tabular}{@{}llrrrrrrrrr}
\toprule
 & & \multicolumn{3}{c}{Target passes} & \multicolumn{3}{c}{\textsc{Memory} vs.\ \textsc{Simple Memory}} & \multicolumn{3}{c}{\textsc{Memory} vs.\ \textsc{Base}} \\
\cmidrule(lr){3-5}\cmidrule(lr){6-8}\cmidrule(lr){9-11}
Suite & Budget & \textsc{Base} & \textsc{Simple} & \textsc{Memory} & $+/{-}$ & $\Delta$ (pp) & $p$ & $+/{-}$ & $\Delta$ (pp) & $p$ \\
\midrule
Coding & 24 & 47/108 & 53/108 & 59/108 & $+16/{-10}$ & \cellcolor[HTML]{C5E5DE}\textcolor[HTML]{20272D}{$+5.6_{\,(-3.7,\,15.7)}$} & 0.38 & $+21/{-9}$ & \cellcolor[HTML]{98CFC4}\textcolor[HTML]{20272D}{$+11.1_{\,(0.9,\,21.3)}$} & 0.072 \\
Coding & 48 & 65/108 & 71/108 & 79/108 & $+20/{-12}$ & \cellcolor[HTML]{98CFC4}\textcolor[HTML]{20272D}{$+7.4_{\,(-4.6,\,19.4)}$} & 0.28 & $+26/{-12}$ & \cellcolor[HTML]{98CFC4}\textcolor[HTML]{20272D}{$+13.0_{\,(2.8,\,24.1)}$} & 0.045 \\
Terminal & 24 & 46/108 & 53/108 & 57/108 & $+14/{-10}$ & \cellcolor[HTML]{C5E5DE}\textcolor[HTML]{20272D}{$+3.7_{\,(-3.7,\,11.1)}$} & 0.48 & $+19/{-8}$ & \cellcolor[HTML]{98CFC4}\textcolor[HTML]{20272D}{$+10.2_{\,(0.0,\,21.3)}$} & 0.11 \\
Terminal & 48 & 63/108 & 68/108 & 75/108 & $+18/{-11}$ & \cellcolor[HTML]{C5E5DE}\textcolor[HTML]{20272D}{$+6.5_{\,(-2.8,\,15.7)}$} & 0.25 & $+22/{-10}$ & \cellcolor[HTML]{98CFC4}\textcolor[HTML]{20272D}{$+11.1_{\,(0.0,\,22.2)}$} & 0.088 \\
\addlinespace[2pt]
Both & 24 & 93/216 & 106/216 & 116/216 & $+30/{-20}$ & \cellcolor[HTML]{C5E5DE}\textcolor[HTML]{20272D}{$+4.6_{\,(-1.4,\,11.1)}$} & 0.20 & $+40/{-17}$ & \cellcolor[HTML]{98CFC4}\textcolor[HTML]{20272D}{$+10.6_{\,(3.2,\,18.1)}$} & 0.011 \\
\addlinespace[2pt]
Both & 48 & 128/216 & 139/216 & 154/216 & $+38/{-23}$ & \cellcolor[HTML]{C5E5DE}\textcolor[HTML]{20272D}{$+6.9_{\,(-0.5,\,14.4)}$} & 0.095 & $+48/{-22}$ & \cellcolor[HTML]{98CFC4}\textcolor[HTML]{20272D}{$+12.0_{\,(4.2,\,19.9)}$} & 0.006 \\
\bottomrule
\end{tabular}
\endgroup

%% file: results/tables/mechanism_action_rows.tex
\begingroup
\small
\setlength{\tabcolsep}{3.6pt}
\renewcommand{\arraystretch}{0.98}
\begin{tabular}{@{}lrrrrrr@{}}
\toprule
 & \multicolumn{3}{c}{Applicable (48 tasks)} & \multicolumn{3}{c}{Near miss (30 tasks)} \\
\cmidrule(lr){2-4}\cmidrule(lr){5-7}
Setting & Action & Check & Pass & Action & Check & Pass \\
\midrule
\textsc{Base} & 21 & 11 & 23 & 7 & 2 & 21 \\
\textsc{Simple Memory} & 24 & 14 & 26 & 16 & 7 & 22 \\
\textsc{Memory} & 43 & 34 & 32 & 6 & 2 & 21 \\
\addlinespace[2pt]
Condition removed & 40 & 28 & 33 & 23 & 15 & 16 \\
Procedure removed & 25 & 14 & 26 & 10 & 4 & 22 \\
Unrelated item & 21 & 10 & 21 & 9 & 4 & 20 \\
\bottomrule
\end{tabular}
\endgroup

%% file: results/tables/acquisition_comparison.tex
\begingroup
\footnotesize
\setlength{\tabcolsep}{2.7pt}
\renewcommand{\arraystretch}{0.98}
\begin{tabular}{@{}lrrrrrrrrrr}
\toprule
 & & \multicolumn{2}{c}{Candidates} & \multicolumn{2}{c}{Approved} & \multicolumn{3}{c}{Paired approvals} & \multicolumn{2}{c}{Hidden pass} \\
\cmidrule(lr){3-4}\cmidrule(lr){5-6}\cmidrule(lr){7-9}\cmidrule(lr){10-11}
Suite & Tasks & Std. & Rerun & Std. & Rerun & Gained & Lost & $\Delta$ (pp) & Std. & Rerun \\
\midrule
Coding & 72 & 30 & 38 & 18 & 30 & 15 & 3 & \cellcolor[HTML]{98CFC4}\textcolor[HTML]{20272D}{$+16.7$} & 48 & 56 \\
Terminal & 72 & 30 & 43 & 19 & 36 & 19 & 2 & \cellcolor[HTML]{98CFC4}\textcolor[HTML]{20272D}{$+23.6$} & 46 & 50 \\
\midrule
Both & 144 & 60 & 81 & 37 & 66 & 34 & 5 & \cellcolor[HTML]{98CFC4}\textcolor[HTML]{20272D}{$+20.1$} & 94 & 106 \\
\bottomrule
\end{tabular}
\endgroup

%% file: results/tables/extension_benchmarks_rows.tex
\begingroup
\small
\setlength{\tabcolsep}{3.6pt}
\renewcommand{\arraystretch}{0.98}
\begin{tabular}{@{}lrrrrrrrr}
\toprule
 &  &  & \multicolumn{3}{c}{Target passes} & \multicolumn{3}{c}{\textsc{Memory} vs.\ \textsc{Simple}} \\
\cmidrule(lr){4-6}\cmidrule(lr){7-9}
Benchmark & Tasks & Triplets & \textsc{Base} & \textsc{Simple} & \textsc{Memory} & Gained & Lost & $\Delta$ (pp) \\
\midrule
SWE-bench Verified & 36 & 108 & 50 & 53 & 57 & 14 & 10 & \cellcolor[HTML]{C5E5DE}\textcolor[HTML]{20272D}{$+3.7$} \\
Terminal-Bench 2 & 8 & 24 & 11 & 12 & 12 & 3 & 3 & \cellcolor[HTML]{E9EBED}\textcolor[HTML]{20272D}{$0.0$} \\
AppWorld & 24 & 72 & 31 & 31 & 34 & 9 & 6 & \cellcolor[HTML]{C5E5DE}\textcolor[HTML]{20272D}{$+4.2$} \\
DS-1000 & 32 & 96 & 67 & 68 & 71 & 13 & 10 & \cellcolor[HTML]{C5E5DE}\textcolor[HTML]{20272D}{$+3.1$} \\
BigCodeBench & 30 & 90 & 67 & 72 & 70 & 7 & 9 & \cellcolor[HTML]{FAEFEA}\textcolor[HTML]{20272D}{$-2.2$} \\
BIRD & 16 & 48 & 22 & 24 & 23 & 5 & 6 & \cellcolor[HTML]{FAEFEA}\textcolor[HTML]{20272D}{$-2.1$} \\
SkillsBench & 10 & 30 & 13 & 14 & 14 & 4 & 4 & \cellcolor[HTML]{E9EBED}\textcolor[HTML]{20272D}{$0.0$} \\
ClassEval & 24 & 72 & 29 & 32 & 37 & 11 & 6 & \cellcolor[HTML]{C5E5DE}\textcolor[HTML]{20272D}{$+6.9$} \\
DA-Code & 20 & 60 & 18 & 18 & 20 & 7 & 5 & \cellcolor[HTML]{C5E5DE}\textcolor[HTML]{20272D}{$+3.3$} \\
\bottomrule
\end{tabular}
\endgroup

%% file: results/figure-sources/table_palette.tex
\begingroup\footnotesize
\setlength{\tabcolsep}{4.3pt}\renewcommand{\arraystretch}{1.08}
\begin{tabular}{@{}lcccc}
Effect size (pp) & Zero & $0<|\Delta|<3$ & $3\leq|\Delta|<7$ & $|\Delta|\geq7$ \\
Gain & \cellcolor[HTML]{E9EBED}\textcolor[HTML]{20272D}{0} & \cellcolor[HTML]{EBF5F3}\textcolor[HTML]{20272D}{$+$} & \cellcolor[HTML]{C5E5DE}\textcolor[HTML]{20272D}{$+$} & \cellcolor[HTML]{98CFC4}\textcolor[HTML]{20272D}{$+$} \\
Loss & \cellcolor[HTML]{E9EBED}\textcolor[HTML]{20272D}{0} & \cellcolor[HTML]{FAEFEA}\textcolor[HTML]{20272D}{$-$} & \cellcolor[HTML]{F2CFBE}\textcolor[HTML]{20272D}{$-$} & \cellcolor[HTML]{E9AD92}\textcolor[HTML]{20272D}{$-$} \\
\end{tabular}\endgroup

%% file: results/tables/shared_gate_rows.tex
\begingroup
\small
\setlength{\tabcolsep}{3.6pt}
\renewcommand{\arraystretch}{0.98}
\begin{tabular}{@{}lcccl}
\toprule
Skill family & Publisher & Evaluator A & Evaluator B & Registry \\
\midrule
CSV round-trip & 9 $\to$ 12 & 9 $\to$ 11 & 9 $\to$ 9 & \cellcolor[HTML]{DDE7F3}\textcolor[HTML]{20272D}{Verified} \\
Unit conversion & 8 $\to$ 10 & 9 $\to$ 10 & 7 $\to$ 10 & \cellcolor[HTML]{DDE7F3}\textcolor[HTML]{20272D}{Verified} \\
Stable sorting & 9 $\to$ 11 & 8 $\to$ 11 & 7 $\to$ 8 & \cellcolor[HTML]{F3F2EF}\textcolor[HTML]{20272D}{Candidate} \\
\bottomrule
\end{tabular}
\endgroup

%% file: results/tables/shared_consumer_rows.tex
\begingroup
\small
\setlength{\tabcolsep}{3.6pt}
\renewcommand{\arraystretch}{0.98}
\begin{tabular}{@{}lrrrrrr}
\toprule
Skill family & Tasks & \textsc{Base} & \textsc{Simple summary} & \textsc{Skill} & $+/{-}$ & $\Delta$ (pp) \\
\midrule
CSV round-trip & 36 & 20 & 22 & 23 & $+6/{-5}$ & \cellcolor[HTML]{EBF5F3}\textcolor[HTML]{20272D}{$+2.8$} \\
Unit conversion & 36 & 21 & 21 & 24 & $+7/{-4}$ & \cellcolor[HTML]{98CFC4}\textcolor[HTML]{20272D}{$+8.3$} \\
\addlinespace[2pt]
Pooled & 72 & 41 & 43 & 47 & $+13/{-9}$ & \cellcolor[HTML]{C5E5DE}\textcolor[HTML]{20272D}{$+5.6$} \\
\bottomrule
\end{tabular}
\endgroup

%% file: results/tables/target_efficiency.tex
\begingroup
\small
\setlength{\tabcolsep}{3.6pt}
\renewcommand{\arraystretch}{0.98}
\begin{tabular}{@{}rlrrrrrr@{}}
\toprule
 & & & \multicolumn{3}{c}{Across all attempts} & \multicolumn{2}{c}{Per pass} \\
\cmidrule(lr){4-6}\cmidrule(lr){7-8}
Budget & Setting & Passes & Tokens (k)/att. & Cache (\%) & Units/att. & Calls & Units \\
\midrule
24 & \textsc{Base} & 93/216 & 159.5 & 31.4 & 0.136 & 37.8 & 0.315 \\
 & \textsc{Simple} & 106/216 & 154.9 & 29.0 & 0.135 & 32.2 & 0.274 \\
 & \textsc{Memory} & 116/216 & 150.2 & 30.8 & 0.128 & 29.2 & 0.239 \\
\addlinespace[2pt]
48 & \textsc{Base} & 128/216 & 298.6 & 32.6 & 0.245 & 41.4 & 0.413 \\
 & \textsc{Simple} & 139/216 & 282.2 & 32.5 & 0.232 & 36.9 & 0.360 \\
 & \textsc{Memory} & 154/216 & 271.8 & 31.2 & 0.227 & 32.1 & 0.318 \\
\bottomrule
\end{tabular}
\endgroup

%% file: tables/all_comparisons.tex
\begingroup\footnotesize
\setlength{\tabcolsep}{3.2pt}
\renewcommand{\arraystretch}{1.0}
\begin{tabular}{@{}lllrrrr}
\toprule
Study & Comparison & Design & Passes & $+/{-}$ & $\Delta$ (pp) & $p$ \\
\midrule
Recurring, 24 calls & \textsc{Memory} vs.\ \textsc{Base} & 72 tasks $\times$ 3 stores & 93 $\to$ 116 & $+40/{-17}$ & \cellcolor[HTML]{98CFC4}\textcolor[HTML]{20272D}{$+10.6_{\,(3.2,\,18.1)}$} & 0.011 \\
 & \textsc{Memory} vs.\ \textsc{Simple} &  & 106 $\to$ 116 & $+30/{-20}$ & \cellcolor[HTML]{C5E5DE}\textcolor[HTML]{20272D}{$+4.6_{\,(-1.4,\,11.1)}$} & 0.20 \\
 & \textsc{Simple} vs.\ \textsc{Base} &  & 93 $\to$ 106 & $+30/{-17}$ & \cellcolor[HTML]{C5E5DE}\textcolor[HTML]{20272D}{$+6.0_{\,(-0.5,\,12.5)}$} & 0.099 \\
Recurring, 48 calls & \textsc{Memory} vs.\ \textsc{Base} & 72 tasks $\times$ 3 stores & 128 $\to$ 154 & $+48/{-22}$ & \cellcolor[HTML]{98CFC4}\textcolor[HTML]{20272D}{$+12.0_{\,(4.2,\,19.9)}$} & 0.006 \\
 & \textsc{Memory} vs.\ \textsc{Simple} &  & 139 $\to$ 154 & $+38/{-23}$ & \cellcolor[HTML]{C5E5DE}\textcolor[HTML]{20272D}{$+6.9_{\,(-0.5,\,14.4)}$} & 0.095 \\
 & \textsc{Simple} vs.\ \textsc{Base} &  & 128 $\to$ 139 & $+31/{-20}$ & \cellcolor[HTML]{C5E5DE}\textcolor[HTML]{20272D}{$+5.1_{\,(-1.4,\,11.6)}$} & 0.17 \\
\addlinespace[2pt]
Nine benchmarks & \textsc{Memory} vs.\ \textsc{Base} & 200 tasks $\times$ 3 stores & 308 $\to$ 338 & $+93/{-63}$ & \cellcolor[HTML]{C5E5DE}\textcolor[HTML]{20272D}{$+5.0$} & 0.020 \\
 & \textsc{Memory} vs.\ \textsc{Simple} &  & 324 $\to$ 338 & $+73/{-59}$ & \cellcolor[HTML]{EBF5F3}\textcolor[HTML]{20272D}{$+2.3$} & 0.26 \\
\addlinespace[2pt]
Transfer distance & near, \textsc{Memory} vs.\ \textsc{Simple} & 24 tasks $\times$ 3 stores $\times$ 2 budgets & 82 $\to$ 94 & $+28/{-16}$ & \cellcolor[HTML]{98CFC4}\textcolor[HTML]{20272D}{$+8.3$} & 0.096 \\
 & adjacent, \textsc{Memory} vs.\ \textsc{Simple} &  & 81 $\to$ 85 & $+29/{-25}$ & \cellcolor[HTML]{EBF5F3}\textcolor[HTML]{20272D}{$+2.8$} & 0.68 \\
 & broad, \textsc{Memory} vs.\ \textsc{Simple} &  & 71 $\to$ 70 & $+14/{-15}$ & \cellcolor[HTML]{FAEFEA}\textcolor[HTML]{20272D}{$-0.7$} & 1.00 \\
\addlinespace[2pt]
Content ablation & applicable, \textsc{Memory} vs.\ \textsc{Simple} & 48 tasks & 26 $\to$ 32 & $+11/{-5}$ & \cellcolor[HTML]{98CFC4}\textcolor[HTML]{20272D}{$+12.5$} & 0.21 \\
 & near miss, \textsc{Memory} vs.\ \textsc{Simple} & 30 tasks & 22 $\to$ 21 & $+4/{-5}$ & \cellcolor[HTML]{F2CFBE}\textcolor[HTML]{20272D}{$-3.3$} & 1.00 \\
\addlinespace[2pt]
Retrieval policy & \textsc{Gated} vs.\ \textsc{Random} & 24 tasks $\times$ 2 repeats & 25 $\to$ 28 & $+7/{-4}$ & \cellcolor[HTML]{C5E5DE}\textcolor[HTML]{20272D}{$+6.2_{\,(-4.2,\,16.7)}$} & 0.46 \\
 & \textsc{Gated} vs.\ \textsc{Base} &  & 25 $\to$ 28 & $+6/{-3}$ & \cellcolor[HTML]{C5E5DE}\textcolor[HTML]{20272D}{$+6.2_{\,(-4.2,\,16.7)}$} & 0.45 \\
\addlinespace[2pt]
Accumulation & accumulating vs.\ frozen & 36 tasks $\times$ 3 orders & 54 $\to$ 60 & $+15/{-9}$ & \cellcolor[HTML]{C5E5DE}\textcolor[HTML]{20272D}{$+5.6$} & 0.31 \\
\addlinespace[2pt]
Shared Skills & \textsc{Skill} vs.\ simple summary & 2 consumers $\times$ 18 tasks $\times$ 2 families & 43 $\to$ 47 & $+13/{-9}$ & \cellcolor[HTML]{C5E5DE}\textcolor[HTML]{20272D}{$+5.6$} & 0.52 \\
 & \textsc{Skill} vs.\ \textsc{Base} &  & 41 $\to$ 47 & $+14/{-8}$ & \cellcolor[HTML]{98CFC4}\textcolor[HTML]{20272D}{$+8.3$} & 0.29 \\
\bottomrule
\end{tabular}
\endgroup

%% file: results/tables/shared_policy_rows.tex
\begingroup
\small
\setlength{\tabcolsep}{3.6pt}
\renewcommand{\arraystretch}{0.98}
\begin{tabular}{@{}lllr@{}}
\toprule
Condition & Starting state & Outcome & Count \\
\midrule
No publication request & Eligible private item & Candidates created & 0/3 \\
Publication check fails & Eligible private item & Candidates created & 0/3 \\
Only one qualifying evaluator & Candidate & Skills verified & 0/3 \\
Consumer did not opt in & Verified & Deliveries & 0/2 \\
Consumer opted in & Verified & Deliveries & 2/2 \\
Authoritative safety failure & Verified & Skills deprecated & 2/2 \\
\bottomrule
\end{tabular}
\endgroup